\documentclass[a4paper,12pt]{article}
\usepackage[utf8]{inputenc}
 
\usepackage[a4paper, margin=2.5cm]{geometry}
 
\usepackage{amsmath,amsfonts,amsthm,amssymb,dsfont}
\usepackage{graphicx,wrapfig,lipsum}
\usepackage[section]{placeins}
\usepackage{float}
 
\usepackage{comment}
 
\usepackage[numbers,sort&compress]{natbib}
 
\usepackage{tikz}
\usetikzlibrary{shapes.geometric,decorations.markings}
\usepackage{subfigure}

\usepackage[hidelinks]{hyperref}
 
\hypersetup{
    colorlinks=true,
    linktocpage=true,
    linkcolor=blue,
    urlcolor=blue,
    citecolor=blue,
}
 
\numberwithin{equation}{section}
\newcommand{\dd}{\mathrm{d}}

\begin{document}
 
\begin{titlepage}
 
\begin{center}
 
$\phantom{.}$\\ \vspace{2cm}
\noindent{\Large{\textbf{ Covariant Krylov complexity and defect CFTs }}}
 
\vspace{1cm}
 

Andrea Conti$^{a}$\footnote{contiandrea@uniovi.es} and  Carlos Nunez$^b$\footnote{c.nunez@swansea.ac.uk} \\

\bigskip\medskip
{\small 

$^a$ Department of Physics, University of Oviedo,
C/ Leopoldo Calvo Sotelo 18, 33007 Oviedo}

\medskip
{\small and}

\medskip
{\small 

Instituto Universitario de Ciencias y Tecnolog\'{\i}as Espaciales de Asturias (ICTEA),\\
Calle de la Independencia 13, 33004 Oviedo, Spain}

\medskip
{\small 

$^b$ Centre for Quantum Fields and Gravity, Department of Physics, Swansea University, Swansea SA2 8PP, United Kingdom}

\end{center}
 
\vspace{0.5cm}
\centerline{\textbf{Abstract}} 
 
\vspace{0.5cm}

 We investigate how superconformal monodromy defects modify the growth of Krylov spread complexity in strongly coupled $\mathcal N=4$ super Yang--Mills theory. Using fully backreacted Type IIB supergravity backgrounds dual to codimension-two defects, we study massive probes falling along both holographic and internal directions. We demonstrate that the radial motion in the AdS$_3$ factor is universal, while the transverse dynamics encodes the defect data. We classify consistent geodesics and their stability, obtaining analytic solutions in terms of elliptic functions and elementary expressions for defects with enhanced $\mathcal N=(4,4)$ supersymmetry. We introduce a covariant prescription relating complexity growth to the spatial momentum measured by static observers. This naturally incorporates motion along multiple directions and reproduces established holographic results. We find  explicit expressions for the complexity growth rate and its acceleration. Remarkably, the conical defect parameter controls qualitative changes in the trajectories, including passages through the smooth geometric core. At late times, complexity exhibits quadratic growth, with a rate that depends explicitly on the defect parameters. We determine the precise enhancement or suppression relative to the defect-free theory, identifying distinctive signatures of the monodromy in the time evolution. Our results suggest that Krylov spread complexity is a powerful dynamical probe of holographic defect conformal field theories and provide a quantitative framework for exploring their strongly coupled dynamics.
 
\vspace*{\fill}
 
\end{titlepage}

\newpage
 
\tableofcontents
\thispagestyle{empty}

\newpage
\setcounter{page}{1}
\setcounter{footnote}{0}

\section{Introduction and General Idea of this paper}
Extended operators such as Wilson lines, surface operators, interfaces and boundaries probe a quantum field theory in ways local operators cannot. They carry their own data, namely the defect spectrum, bulk-to-defect couplings, one-point functions and defect anomalies, none of which is fixed by the ambient CFT \cite{Billo:2016cpy,Andrei:2018die}. Krylov-space complexity, for its part, has become a sharp diagnostic of how states and operators spread under time evolution, with a natural gravitational dual in the motion of probes. In this paper we bring the two together. We compute, at strong coupling and using a top-down holographic dual, how a superconformal monodromy defect of $\mathcal N=4$ SYM modifies the growth of the spread complexity of a locally excited state. \\

\paragraph{\hfill Defects in holography\hfill}\mbox{}\\

The first holographic duals of defect CFTs used probe branes wrapping an AdS$_{p+1}\subset$ AdS$_{d+1}$ slice \cite{Karch:2000ct,Karch:2000gx,DeWolfe:2001pq}. Fully back-reacted solutions followed. They include the Janus and half-BPS interface geometries of type IIB \cite{Bak:2003jk,Freedman:2003ax,DHoker:2007zhm} and the bubbling duals of the Gukov--Witten surface operators of $\mathcal N=4$ SYM \cite{Gukov:2006jk,Gomis:2007fi,Drukker:2008wr}. More recent examples are AdS$_3$ solutions dual to two-dimensional defects \cite{Lozano:2019ywa,Lozano:2024idt} and surface defects in six-dimensional SCFTs \cite{Faedo:2020nol,Conti:2024qgx,Apruzzi:2024ark,Lozano:2022ouq}. In all cases the metric is a fibration of AdS$_{p+1}$ over the remaining directions, which geometrises the preserved conformal group. These backgrounds have been used to compute submanifold and defect Weyl anomalies \cite{Graham:1999pm,Jensen:2018rxu,Chalabi:2020iie} and defect entanglement entropies \cite{Jensen:2013lxa,Estes:2014hka,Rodgers:2018mvq}, and to constrain defect RG flows \cite{Jensen:2015swa,Kobayashi:2018lil}.

{Codimension-two \emph{monodromy} defects are those around which a field of charge $q$ under a U(1) global symmetry picks up a phase, $\phi(\theta+2\pi)=e^{2\pi i q\alpha}\,\phi(\theta)$, where $\alpha$ is the monodromy.} {They have been studied in free and weakly coupled theories \cite{Soderberg:2017oaa,Yamaguchi:2016pbj,Giombi:2021uae,Bianchi:2021snj,SoderbergRousu:2023pbe,Chalabi:2021jud}, and recent work has shown how 't Hooft anomalies constrain their symmetries \cite{Copetti:2026ncv,BoyleSmith:2026eac}.} Classes of superconformal monodromy defects of $\mathcal N=4$ SYM were recently studied in \cite{Arav:2024exg,Conti:2025wwf,Roberts:2026vzo}. The ones we consider here are dual to solutions of the U(1)$^3$ truncation of $D=5$ maximal gauged supergravity \cite{Cvetic:1999xp}. Locally these are the spindle and disc solutions \cite{Ferrero:2020laf,Boido:2021szx,Ferrero:2021etw,Couzens:2021tnv}, but with a non-compact cigar coordinate. Their defect data, including the defect entanglement entropy, were obtained in \cite{Arav:2024exg,Conti:2025wwf}. These backgrounds are the arena of this paper. Recent holographic studies have extended monodromy defects to maximally supersymmetric Yang--Mills theories in other dimensions \cite{Conti:2025qwn}, and developed holographic renormalisation and reconstruction of defect observables \cite{arXiv:2501.17923,arXiv:2606.03106}.

Let us now briefly review the physical quantity we calculate in defect CFTs, the Krylov spread complexity.

\paragraph{\hfill Krylov and spread complexity in holography\hfill}\mbox{}\\

Given a Hamiltonian $H$ and an initial state $|\psi_0\rangle$, the Lanczos algorithm builds an orthonormal basis $\{|K_n\rangle\}$ of the span of $\{H^k|\psi_0\rangle\}$ in which $H$ is tridiagonal, with coefficients $a_n,b_n$. The evolved state $|\psi(t)\rangle=\sum_n\psi_n(t)|K_n\rangle$ then describes a particle hopping on a half-line. The \emph{spread complexity} $C_K(t)=\sum_n n|\psi_n(t)|^2$ is its mean position, and it minimises the spread of the state over all choices of basis at early times \cite{Balasubramanian:2022tpr}. For operators, the same construction gives Krylov complexity \cite{Parker:2018yvk,Barbon:2019wsy,Rabinovici:2020ryf}. All Lanczos coefficients follow from the return amplitude $S(t)=\langle\psi_0|e^{-iHt}|\psi_0\rangle$, which makes the formalism computable. Its growth patterns have been proposed as diagnostics of chaos \cite{Parker:2018yvk,Dymarsky:2021bjq,Avdoshkin:2022xuw}; see \cite{Nandy:2024evd,Rabinovici:2025otw,Baiguera:2025dkc, arXiv:2608.26825} for reviews. The links between Lanczos coefficients, orthogonal polynomials and spectral statistics have been explored in \cite{arXiv:2512.15857,Muck:2026top,arXiv:2608.10072,arXiv:2608.07412}. For generalised coherent states, such as the SL$(2,\mathbb R)$ states created by local primaries in a CFT, the Lanczos coefficients are fixed by the group and $C_K$ has a geometric meaning \cite{Caputa:2021sib,Dymarsky:2021bjq,Caputa:2021ori}.

On the gravity side, Susskind proposed that complexity growth is measured by the momentum of infalling objects \cite{Susskind:2018tei}. Barb\'on, Mart\'{\i}n-Garc\'{\i}a and Sasieta made this precise and proved it for the volume prescription \cite{Barbon:2019tuq,Barbon:2020olv,Barbon:2020uux}. In JT gravity and double-scaled SYK, Krylov and spread complexity equal the length of the Einstein--Rosen bridge \cite{Jian:2020qpp,Rabinovici:2023yex,Ambrosini:2024sre,Heller:2024ldz,Fu:2025kkh}.

In higher-dimensional AdS/CFT, the authors of \cite{Caputa:2024sux} showed the following for a 2d holographic CFT in the state $e^{-\epsilon H}\mathcal O|0\rangle$: the rate $\dot C_K=-p_\rho/\epsilon$ equals the proper radial momentum of a particle of mass $m=\Delta$ released from rest at depth $\epsilon$, so that $C_K=\Delta t^2/(2\epsilon^2)$ in the vacuum. This relation has been reinterpreted through bulk observers \cite{Li:2025fqz,Li:2026pdh}, generalised and scrutinised \cite{Fan:2024iop,He:2024pox,Das:2024tnw,Aguilar-Gutierrez:2025kmw,Alfinito:2026vah,Fatemiabhari:2026eem,Bhattacharya:2026ybq}, and extended to local quenches, where the tip of an end-of-the-world brane plays the role of the particle \cite{Caputa:2025dep}.

A programme of top-down applications followed. It covers $\mathcal N=4$ SYM and its Coulomb branch, conformal quivers, 6d SCFTs, confining and cascading theories, and charged and extended probes \cite{Fatemiabhari:2025cyy,Fatemiabhari:2025usn,Fatemiabhari:2025poq,Fatemiabhari:2026goj,Fatemiabhari:2026rob,Zoakos:2026obl,Nastase:2026lhz,Graef:2026pzv,Roychowdhury:2026sgg,Nunez:2026vhw,Chatzis:2026ekd,Chatzis:2026oou}; see \cite{Anegawa:2024wov,Jiang:2025wpj,Jiang:2026ejp} for field-theory links to confinement. Its main lesson is that in ten- or eleven-dimensional backgrounds the probe also moves along internal directions. The ``proper radial momentum'' then requires a prescription: chain-rule definitions \cite{Fatemiabhari:2025poq,Fatemiabhari:2026rob}, or a Routhian reduction when charges are conserved \cite{Chatzis:2026oou,Chatzis:2026ekd}. Complementary holographic studies address Lifshitz and hyperscaling-violating geometries, deformed superstrings and the dependence on probe and frame \cite{arXiv:2610.13555,arXiv:2606.31724,arXiv:2601.06555, Bravo-Gaete:2026gez}. Other geometric connections involve operator complexity in three-dimensional gravity, finite-cutoff double-scaled SYK and Krylov-chain dynamics in thermal AdS$_2$ \cite{arXiv:2608.19373,arXiv:2610.20703,arXiv:2610.01862}. Let us now describe the general idea of this work.

\subsection{General Idea of this paper}\label{sec:idea}

Place a superconformal monodromy defect $\mathcal D$ of $\mathcal N=4$ SYM, labelled by its conical parameter $n$ and two flavour monodromies \cite{Arav:2024exg}, along a plane $\Sigma\simeq\mathbb R^{1,1}$. Prepare the state
\begin{equation}
|\psi_0\rangle=\mathcal N\,e^{-\epsilon H}\,\mathcal O(x_0)\,|0\rangle_{\mathcal D}\,,
\end{equation}
where $\mathcal O$ is a scalar primary of large dimension $\Delta$ inserted at distance $\rho_0$ from $\Sigma$. The question we ask is\\
{\it how does the growth of its spread complexity depend on the defect? }
\\
The question is interesting for three reasons.
\begin{itemize}
\item{The defect makes spread complexity non-universal.} 
\end{itemize}
Without $\mathcal D$, the return amplitude is fixed by conformal symmetry. The state is then an SL$(2,\mathbb R)$ coherent state and $C_K(t)$ is the same at any coupling \cite{Caputa:2021sib,Dymarsky:2021bjq,Caputa:2021ori,Caputa:2024sux}. In a defect CFT, $S(t)$ is a two-point function of $\mathcal O$ in the presence of $\mathcal D$. It depends on cross-ratios built from $t$, $\epsilon$ and $\rho_0$, and is governed by the bulk-to-defect OPE \cite{Billo:2016cpy}. For a monodromy defect the defect primaries have transverse spins shifted by the monodromy \cite{Soderberg:2017oaa,Giombi:2021uae,Bianchi:2021snj}. The Lanczos coefficients therefore become probes of defect data. They provide a dynamical counterpart of static defect observables such as the defect central charges and the defect entanglement entropy \cite{Jensen:2018rxu,Chalabi:2020iie,Conti:2025wwf}. In the bulk, the ratio $\rho_0/\epsilon$ is encoded in the initial position $y_0$ of the probe along the cigar. For $n=1$ this is exact. We have AdS$_5$ in AdS$_3$ slicing.
\begin{itemize}
\item{Monodromy defects connect to several recent field-theory developments.}
\end{itemize}
A conical monodromy defect is related to supersymmetric R\'enyi entropies \cite{Bianchi:2015liz}. For the defects considered here, these were computed in \cite{Arav:2024exg}, see also \cite{Arav:2024wyg}. A flavour monodromy bounds a topological symmetry operator, which is the object inserted in symmetry-resolved Krylov and spread complexities \cite{Caputa:2025mii,Caputa:2025ozd}. Our set-up also complements the BCFT and local-quench analysis of \cite{Caputa:2025dep}, where the inhomogeneity is a boundary rather than a codimension-two defect. The strong-coupling results of this work provide a benchmark for field-theory computations of Krylov complexity in defect CFTs. Recent studies of symmetry-resolved operator and state complexity \cite{arXiv:2608.19346,arXiv:2611.29425} motivate the study of Lanczos data in fixed flavour-charge sectors of monodromy defects.
\begin{itemize}
\item{The set-up is a clean top-down test of the momentum--complexity dictionary.} 
\end{itemize}
The ten-dimensional dual is a warped product of AdS$_3$, a cigar $(y,z)$ that caps off smoothly, and a squashed S$^5$. A probe released from rest falls in the AdS$_3$ radial direction $r$, is pushed along $y$ by the warp factor, and could move on S$^5$. Since no single proper radial coordinate exists, we propose to take as momentum the norm of the spatial momentum measured by the static observer,
\begin{equation}
\dot C_K=-\frac{L~ p}{\epsilon}\,,\qquad p=-\sqrt{h^{ab}p_ap_b}\,.
\end{equation}
This quantity is invariant under all spatial diffeomorphisms, including those that mix radial and internal directions. It reduces to the proper momentum of \cite{Caputa:2024sux} for motion along one direction and reproduces the prescriptions of \cite{Fatemiabhari:2025poq,Fatemiabhari:2026rob}.

We find that on the stable fixed-angle loci of S$^5$ the dynamics separates. The AdS$_3$ motion $r(t)$ is universal, and all defect information sits in $y(t)$. This motion is given by Jacobi elliptic functions when two charges coincide, and is elementary for the $\mathcal N=(4,4)$ defect. The conical parameter controls the qualitative behaviour. Indeed,  for $n<1$ the probe crosses the smooth core, possibly several times, before reaching the Poincar\'e horizon, while for $n\ge1$ it never does. At late times $y$ freezes at a value $y_\infty$, and the rate of change of the complexity becomes linear. Relative to $\mathcal N=4$ SYM, the late-time ratio of rates-of-change is $1/\sqrt{y_\infty}$. It lies between $1$ and $\sqrt n$ for $n>1$, and for $n<1$ it develops dips and hills  that count the core crossings. The same parameter $n$ controls the defect anomalies $b$ and $h_{\mathcal D}$ \cite{Arav:2024exg,Conti:2025wwf}.

The material in this work is distributed as follows.  In Section \ref{sec:background} we carefully describe the holographic dual to the two-dimensional monodromy defects in ${\cal N}=4$ SYM.
Section~\ref{sec:computing} studies the geodesics. This is an intensive discussion showing that the CFT$_2$ rules the motion in $r(t)$, whilst the information about the defect is encoded in the $y(t)$-motion. Section~\ref{sec:section4} introduces the covariant prescription and computes the complexity in the presence of defects and compares it with the one obtained in ${\cal N}=4$ SYM. Section \ref{conclusions} presents a summary of our findings and a forward looking set of conclusions.  The various appendices collect important technical details.

\section{The monodromy defect solution}\label{sec:background}
The model we consider is the 5D U(1)$^3$ truncation of SO$(6)$ maximal gauged supergravity, summarised in \cite{Cvetic:1999xp}. The defect solution \cite{Ferrero:2021etw,Conti:2025wwf} is
\begin{equation}
\begin{aligned}\label{eq:5Dmetric}
\dd s_5^2 & =\frac{H^{1/3}}{g^2}\left[\dd s^2(\mathrm{AdS}_3)+\frac{1}{4P}\,\dd y^2+\frac{P}{H}\,n^2\,\dd z^2\right], \\[2mm]
A^I & =\left(\alpha^I-\frac{n}{g}\,\frac{y}{h_I}\right)\dd z,\qquad
X^I=\frac{H^{1/3}}{h_I},
\end{aligned}
\end{equation}
with $I=1,2,3$. Here $\dd s^2(\mathrm{AdS}_3)$ is a unit-radius metric on $\mathrm{AdS}_3$. The functions $h_I$, $H$ and $P$ depend only on $y$:
\begin{equation}\label{eq:5Dfunctions}
h_I=y+q_I,\qquad H=h_1h_2h_3,\qquad P=H-y^2 ,
\end{equation}
where the $q_I$ are constants. The coordinate $z$ parametrises $\text{S}^1$ with period $2\pi$, and $n$ is a conical singularity parameter. Here $g$ is the gauge coupling, and the $\alpha^I$ are constants fixed by the boundary conditions. Setting $q_I=0$ and $n=1$ gives the maximally symmetric $\mathrm{AdS}_5$ vacuum, with radius $L=1/g$. The solution generically preserves $\mathcal N=(0,2)$ supersymmetry, that is, two Poincar\'e and two superconformal supercharges. 

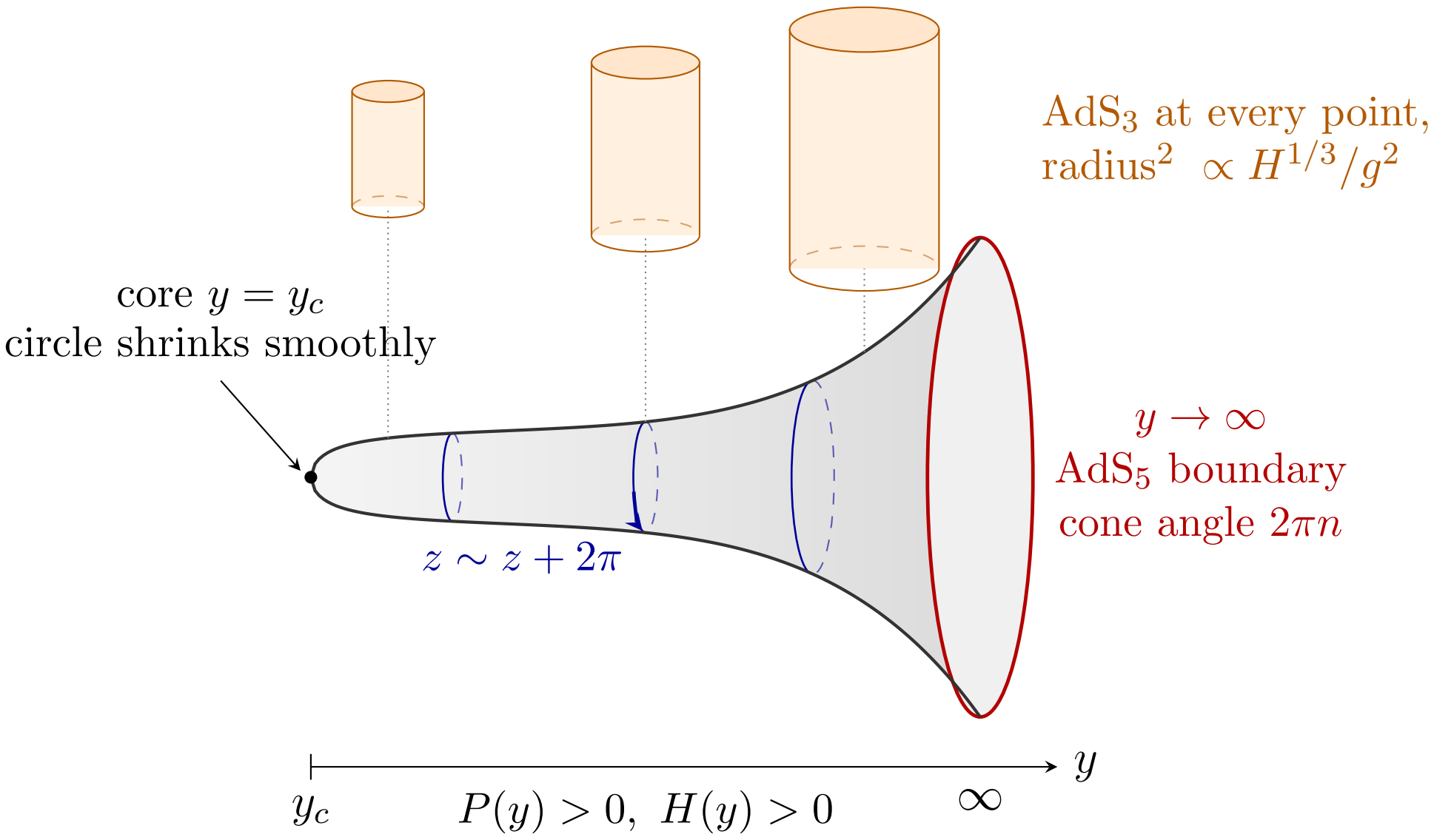
\begin{figure}[H]
\centering
\begin{tikzpicture}[scale=1.15,
  prof/.style={line width=0.8pt, black!80},
  ring/.style={line width=0.5pt, blue!60!black},
  ringback/.style={line width=0.4pt, blue!60!black, dashed, opacity=0.6}]
  \def\xmax{5.2}
  \tikzset{declare function={Rp(\x)=sqrt(0.36*\x/(1+\x/0.45)+(0.034*(exp(\x/1.3)-1))^2);}}
  \fill[left color=gray!8, right color=gray!28]
    plot[variable=\t,domain=0:\xmax,samples=160] ({\t},{Rp(\t)})
    -- plot[variable=\t,domain=\xmax:0,samples=160] ({\t},{-Rp(\t)}) -- cycle;
  \foreach \r in {1.1,2.6,3.9}{
    \pgfmathsetmacro{\X}{\r}
    \pgfmathsetmacro{\R}{Rp(\r)}
    \draw[ringback] (\X,\R) arc[start angle=90,end angle=-90,x radius=0.22*\R,y radius=\R];
    \draw[ring] (\X,\R) arc[start angle=90,end angle=270,x radius=0.22*\R,y radius=\R];
  }
  \pgfmathsetmacro{\Xb}{\xmax}
  \pgfmathsetmacro{\Rb}{Rp(\xmax)}
  \fill[gray!12] (\Xb,0) ellipse[x radius=0.22*\Rb,y radius=\Rb];
  \draw[line width=0.9pt, red!70!black] (\Xb,0) ellipse[x radius=0.22*\Rb,y radius=\Rb];
  \draw[prof] plot[variable=\t,domain=0:\xmax,samples=160] ({\t},{Rp(\t)});
  \draw[prof] plot[variable=\t,domain=0:\xmax,samples=160] ({\t},{-Rp(\t)});
  \pgfmathsetmacro{\Xr}{2.6}
  \pgfmathsetmacro{\Rr}{Rp(2.6)}
  \draw[->,>=stealth, blue!60!black, line width=0.9pt]
    ({\Xr+0.22*\Rr*cos(195)},{\Rr*sin(195)}) arc[start angle=195,end angle=255,x radius=0.22*\Rr,y radius=\Rr];
  \node[blue!60!black, anchor=north east, font=\small] at (\Xr-0.05,-\Rr+0.05) {$z\sim z+2\pi$};
  \fill[black] (0,0) circle (1.4pt);
  \draw[<-,>=stealth] (-0.08,0.05) -- (-0.7,0.75) node[above, align=center, font=\small]
    {core $y=y_c$\\[-1pt] circle shrinks smoothly};
  \node[red!70!black, align=center, font=\small, anchor=west] at (\Xb+0.45,0)
    {$y\to\infty$\\ AdS$_5$ boundary\\ cone angle $2\pi n$};
  \foreach \r/\s in {0.6/0.28,2.6/0.42,4.3/0.58}{
    \pgfmathsetmacro{\X}{\r}
    \pgfmathsetmacro{\R}{Rp(\r)}
    \pgfmathsetmacro{\Y}{2.55}
    \draw[densely dotted, gray] (\X,\R) -- (\X,\Y-1.6*\s);
    \fill[orange!12] (\X-\s,\Y-1.6*\s) rectangle (\X+\s,\Y+1.6*\s);
    \fill[orange!20] (\X,\Y+1.6*\s) ellipse[x radius=\s,y radius=0.3*\s];
    \draw[orange!70!black] (\X,\Y+1.6*\s) ellipse[x radius=\s,y radius=0.3*\s];
    \draw[orange!70!black] (\X-\s,\Y+1.6*\s) -- (\X-\s,\Y-1.6*\s);
    \draw[orange!70!black] (\X+\s,\Y+1.6*\s) -- (\X+\s,\Y-1.6*\s);
    \draw[orange!70!black] (\X-\s,\Y-1.6*\s) arc[start angle=180,end angle=360,x radius=\s,y radius=0.3*\s];
    \draw[orange!70!black, dashed, opacity=0.5] (\X-\s,\Y-1.6*\s) arc[start angle=180,end angle=0,x radius=\s,y radius=0.3*\s];
  }
  \node[orange!70!black, font=\small, anchor=west, align=left] at (\Xb+0.35,2.6)
    {AdS$_3$ at every point,\\ radius$^2\ \propto H^{1/3}/g^2$};
  \draw[->,>=stealth] (0,-2.25) -- (\Xb+0.6,-2.25) node[right] {$y$};
  \draw (0,-2.15) -- (0,-2.35) node[below] {$y_c$};
  \node[below] at (\Xb,-2.3) {$\infty$};
  \node[font=\small] at (0.5*\Xb,-2.6) {$P(y)>0,\ H(y)>0$};
\end{tikzpicture}
\caption{Schematic picture of the five-dimensional defect geometry \eqref{eq:5Dmetric}. The $(y,z)$ directions form a cigar. The $z$ circle, $z\sim z+2\pi$, shrinks smoothly at the core $y=y_c$, and grows towards the $\mathrm{AdS}_5$ boundary at $y\to\infty$, where the conical parameter $n$ appears. Over every point of the cigar sits a unit-radius $\mathrm{AdS}_3$, warped by $H^{1/3}/g^2$. The coordinate $y$ ranges over $[y_c,\infty)$, where $P>0$ and $H>0$.}
\label{fig:defect}
\end{figure}

The function $P$ is a cubic polynomial in $y$, and its roots and the range of $y$ determine the global structure of the solution. The metric \eqref{eq:5Dmetric} has the correct signature only where $H>0$ and $P>0$. At a simple root of $P$ the $z$ circle shrinks at a finite distance. Taking $y$ to range from the largest root $y_c$ to infinity gives the defect solution. The geometry caps off at the core $y=y_c$, so $y\in[y_c,\infty)$, with the $\mathrm{AdS}_5$ boundary at $y\to\infty$, up to a conical singularity $n$ (see Figure~\ref{fig:defect}).

Taking instead $y$ in a compact interval between two consecutive roots, on which $P>0$, gives a compact geometry. Depending on the values of the parameters, this can be a spindle \cite{Ferrero:2020laf,Boido:2021szx,Ferrero:2021etw} or a disc \cite{Couzens:2021tnv}. In this work we are not interested in this regime.

The parameters of the solution are related to the data of the dual defect \cite{Arav:2024exg,Conti:2025wwf}. In fact, the defect is characterised by the conical parameter $n$ and the monodromies of the gauge fields, which approach constants at the boundary,
\begin{equation}\label{eq:monodromies}
\hat\mu_I\equiv\lim_{y\to\infty}A^I_z.
\end{equation}
Supersymmetry relates the R-symmetry monodromy to the conical parameter. The Killing spinor is charged under $A_R=A^1+A^2+A^3$, and its smoothness at the core, where the $z$ circle shrinks, fixes its charge along $z$. At the boundary the R-symmetry holonomy must then compensate the conical angle \cite{Arav:2024exg},
\begin{equation}\label{eq:muR}
g~\mu_R\equiv g(\hat\mu_1+\hat\mu_2+\hat\mu_3)=1-n,
\end{equation}
so that only two flavour monodromies are independent. Following the conventions of \cite{Arav:2024exg}, both for the R-symmetry and for the flavour monodromies, we take the latter to be
\begin{equation}\label{eq:muF}
\mu_F\equiv\hat\mu_1-\hat\mu_2\,,\qquad \mu_{F'}\equiv\frac23\,\big(\hat\mu_1+\hat\mu_2-2\hat\mu_3\big)\,.
\end{equation}
From the $\mathcal N=1$ point of view, these are the flavour monodromies that couple to the currents of the Cartan U$(1)_F\times$U$(1)_{F'}$ of the SU$(3)\subset$ SU$(4)$ that commutes with U$(1)_R$, so that $A^IJ_I=A_RJ_R+A_FJ_F+A_{F'}J_{F'}$. Moreover, $\mu_F$ is the monodromy of the U$(1)_F\subset$ SU$(2)$ flavour symmetry that survives in the Leigh--Strassler theory \cite{Arav:2024exg}. \\

Requiring the bulk geometry to be smooth at the core, and the gauge fields to be regular there, where the $z$ circle shrinks, fixes the four parameters $(q_1,q_2,q_3,y_c)$ in terms of the three defect data $(n,\mu_F,\mu_{F'})$. The core $y_c$ is then a simple root of $P$ and the bulk is smooth there {such that the conical singularity parametrised by $n$ only appears in the boundary metric for $y \to \infty$}. The derivation and the explicit expressions for $q_I$ and $y_c$ are given in Appendix~\ref{app:parameters}.~\\

One can uplift \eqref{eq:5Dmetric} to a full Type IIB background, using \cite{Cvetic:1999xp}. In Appendix~\ref{app:upliftIIB}, we review the Type IIB metric and five-form in detail. Here, we just quote the 10D metric, which is useful in what follows.

In Poincar\'e coordinates, $\dd s^2(\mathrm{AdS}_3)=e^{2r}\big(-\dd t^2+\dd x^2\big)+\dd r^2$, and with $A^I=a^I(y)\,\dd z$, the ten-dimensional metric reads
\begin{equation}\label{eq:10Dexplicit}
\begin{aligned}
\dd s_{10}^2={}&\frac{\tilde\Delta^{1/2}H^{1/3}}{g^2}\left[e^{2r}\big(-\dd t^2+\dd x^2\big)+\dd r^2+\frac{\dd y^2}{4P}+\frac{P}{H}\,n^2\dd z^2\right]\\
&+\frac{1}{g^2\,\tilde\Delta^{1/2}H^{1/3}}\sum_{I=1}^3 h_I\Big[(\dd\mu^I)^2+(\mu^I)^2\big(\dd\phi_I+g\,a^I(y)\,\dd z\big)^2\Big].
\end{aligned}
\end{equation}
We defined
\begin{equation}
\mu^1=\sin\theta,~\mu^2=\cos\theta\sin\psi,~\mu^3=\cos\theta\cos\psi,~~~\tilde{\Delta}=\sum_{I=1}^3 X^I (\mu^I)^2.\label{definitionszz}\end{equation}
We now study massive particle geodesics in this Type IIB background.

\section{Radial geodesics and complexity}\label{sec:computing}
 
In this section we study the motion of a particle that falls radially, without rotating in the five-sphere. We compute its momentum (which later is associated with the rate of change of the Krylov spread complexity). The arena for our calculations is the defect solution in  type IIB supergravity displayed in eq. (\ref{eq:10Dexplicit}). The details are reviewed in Appendix~\ref{app:5Dsolution}.

\subsection{Equations of motion}

We consider a probe particle of mass $m$ moving along a timelike geodesic of eq.\eqref{eq:10Dexplicit}, 
with action
\begin{equation}\label{eq:ppaction}
S=-m\int\dd\tau\,\sqrt{-g_{MN}\,\dot x^M\dot x^N}\,.
\end{equation}
We work in the static gauge $t=\tau$, take $r=r(t)$, $y=y(t)$, $\theta=\theta(t)$ and $\psi=\psi(t)$. We  fix  the coordinates $x$, $z$ and $\phi_I$ to constant values. This is a consistent truncation of the most generic case. The Lagrangian is
\begin{equation}\label{eq:Lthetapsi}
L=-m\sqrt{\,W\big[e^{2r}-\dot r^2-\mathcal K\dot y^2\big]
-\frac{1}{g^4\,W}\sum_I h_I\,(\dot\mu^I)^2\,}\, ,
\end{equation}
where we defined
\begin{equation}\label{eq:WcalK}
W=\frac{\tilde\Delta^{1/2}H^{1/3}}{g^2},\qquad \mathcal K=\frac{1}{4P}.
\end{equation}
Fixing $x$, $z$ and $\phi_I$ is consistent, as the metric does not depend on these coordinates (these are isometries) and their momenta vanish on the ansatz. Finding solutions to the equations of motion with fixed $\theta$ and $\psi$ is less trivial, because the warp factor $W$ depends on them through $\tilde\Delta$. As the angular velocities enter eq. \eqref{eq:Lthetapsi} quadratically, the $\theta$ and $\psi$ equations evaluated at $\dot\theta=\dot\psi=0$ reduce to $\partial_\theta W=\partial_\psi W=0$. Hence $\theta=\theta_0$, $\psi=\psi_0$ is a consistent truncation if and only if
\begin{equation}\label{eq:consistency}
\partial_\theta\tilde\Delta\big(y,\theta_0,\psi_0\big)=\partial_\psi\tilde\Delta\big(y,\theta_0,\psi_0\big)=0.
\end{equation}
This condition must hold for all $y$ along the trajectory. In this simplified case the Lagrangian becomes
\begin{equation}\label{eq:L0}
L_0=-m\sqrt{W\big[e^{2r}-\dot r^2-\mathcal K\dot y^2\big]}\,.
\end{equation}
Using the expression for $\tilde{\Delta}$ in eq.(\ref{definitionszz}), see also eq. \eqref{eq:Deltatilde}, we have
\begin{equation}\label{eq:dDelta}
\partial_\theta\tilde\Delta=\sin2\theta\,\big(X^1-X^2\sin^2\psi-X^3\cos^2\psi\big),\qquad
\partial_\psi\tilde\Delta=\cos^2\theta\,\sin2\psi\,\big(X^2-X^3\big),
\end{equation}
with $\theta,\psi\in[0,\pi/2]$. For generic $q_I$ the functions $X^I(y)$ are linearly independent, so \eqref{eq:consistency} requires $\sin2\theta=\cos^2\theta\sin2\psi=0$. The geodesic must then sit at one of the three points where a single $\mu^I=1$. At these points, $\tilde\Delta=X^I$. At a general point of $\text{S}^5$ the warp factor can be written as
\begin{equation}\label{eq:Wgeneral}
W=\frac{1}{g^2}\sqrt{(\mu^1)^2\,h_2h_3+(\mu^2)^2\,h_1h_3+(\mu^3)^2\,h_1h_2}\,,
\end{equation}
so that at the point $\mu^I=1$ it reduces to
\begin{equation}\label{eq:Wpoint}
W=\frac{\sqrt{h_Jh_K}}{g^2},\qquad \{I,J,K\}=\{1,2,3\}.
\end{equation}
 
For special values of the $q_I$ the solution lies in a further truncation of the STU model, and in some cases supersymmetry is enhanced. In some of these cases, the consistent set of $\theta_0$ and $\psi_0$ is larger than for generic charges. We discuss four such cases in Appendix~\ref{app:truncations}.
 
Not all of the $\mu^I = 1$ loci are stable given generic values of $q_I$. Since a massive particle is pulled towards smaller values of $\tilde\Delta$, the stable geodesic sits at the point $\mu^I=1$ with the largest charge $q_I$, while the other two points are unstable. We show this in Appendix~\ref{app:stability}. We now solve the equations of motion on the consistent loci found above. There $\theta=\theta_0$ and $\psi=\psi_0$ at all times, and from now on we denote the Lagrangian in eq.\eqref{eq:L0} simply by $L$,
\begin{equation}\label{eq:W0}
L=-m\sqrt{W(y)\big[e^{2r}-\dot r^2-\mathcal K(y)\,\dot y^2\big]},\qquad
W(y)\equiv W\big(y,\theta_0,\psi_0\big) ,
\end{equation}
where $W$ is given by eq.\eqref{eq:Wgeneral} at the chosen point and $\mathcal K$ is given by eq.\eqref{eq:WcalK}. Both functions now depend on $y$ alone, and a prime denotes $\dd/\dd y$. To avoid confusion with the functions $H$ and $P$ of the solution, we denote the conserved Hamiltonian by $\mathcal H$ and write the canonical momenta in lower case, as $(p_r,p_y)$.
 
The Lagrangian \eqref{eq:L0} does not depend explicitly on $t$, so the Hamiltonian is conserved. With the momenta
\begin{equation}\label{eq:momenta}
p_r=\frac{\partial L}{\partial\dot r}=\frac{mW\dot r}{\sqrt{W\big[e^{2r}-\dot r^2-\mathcal K\dot y^2\big]}},\qquad
p_y=\frac{\partial L}{\partial\dot y}=\frac{mW\mathcal K\dot y}{\sqrt{W\big[e^{2r}-\dot r^2-\mathcal K\dot y^2\big]}} ,
\end{equation}
the Hamiltonian is
\begin{equation}\label{eq:hamiltonian}
\mathcal H=\dot r\,p_r+\dot y\,p_y-L=\frac{m\,e^{2r}\,W}{\sqrt{W\big[e^{2r}-\dot r^2-\mathcal K\dot y^2\big]}} .
\end{equation}
Solving \eqref{eq:hamiltonian} for $\dot y$ at fixed $\mathcal H$ gives
\begin{equation}\label{eq:Fdef}
\dot y^2=F(r,\dot r,y)\equiv\frac{(e^{2r}- \dot r^2)\mathcal H^2-e^{4r}m^2W}{\mathcal H^2\mathcal K} .
\end{equation}
Equivalently, the square root in the Lagrangian can be traded for the Hamiltonian:
\begin{equation}\label{eq:onshell}
\sqrt{W\big[e^{2r}-\dot r^2-\mathcal K\dot y^2\big]}=\frac{m\,e^{2r}W}{\mathcal H},\qquad e^{2r}-\dot r^2-\mathcal K\dot y^2=\frac{m^2e^{4r}W}{\mathcal H^2} .
\end{equation}
Conservation of $\mathcal H$ gives a single first-order relation, \eqref{eq:Fdef}, between the two unknown functions $r(t)$ and $y(t)$. Combining it with the $y$ equation of motion, as shown in Appendix~\ref{app:reom}, both the $r$ and the $y$ equations reduce to an equation for $r(t)$ alone. This equation and its  solution are,
\begin{equation}\label{eq:req}
\ddot r-2\dot r^2+e^{2r}=0 ,~~~~r(t)=-\frac12\log\!\big[(t-t_0)^2+c_1\big]
\end{equation}
with integration constants $t_0$ and $c_1$. This is the timelike radial geodesic equation of Poincar\'e $\mathrm{AdS}_3$. It is independent of the charges $q_I$, of the parameter $n$ and of the point on $\text{S}^5$. In fact,  all the information about the defect is carried by the motion in $y$.

We must set some initial conditions. We impose that the particle starts at rest at the cutoff surface, $\dot r(0)=0$ and $r(0)=r_{uv}$. This fixes $t_0=0$ and $c_1=e^{-2r_{uv}}$:
\begin{equation}\label{eq:rsol}
e^{2r(t)}=\frac{1}{t^2+e^{-2r_{uv}}},\qquad \dot r=-\frac{t}{t^2+e^{-2r_{uv}}} .
\end{equation}
Since $\dot r<0$ for $t>0$, the particle moves away from the boundary of $\mathrm{AdS}_3$ at $r\to+\infty$ towards the Poincar\'e horizon at $r\to-\infty$. The horizon is reached as $t\to\infty$. 
 
Inserting \eqref{eq:rsol} into \eqref{eq:Fdef} and using $e^{2r}-\dot r^2=e^{-2r_{uv}}e^{4r}$, together with \eqref{eq:WcalK},
\begin{equation}\label{eq:ydotsol}
\dot y=\pm\frac{2}{\mathcal H\,\big(t^2+e^{-2r_{uv}}\big)}\sqrt{P(y)\Big[e^{-2r_{uv}}\mathcal H^2-m^2W(y)\Big]} .
\end{equation}
The variables separate, and the time integral gives,
\begin{equation}\label{eq:yint}
\int\frac{\dd y}{2\sqrt{P(y)\big[e^{-2r_{uv}}\mathcal H^2-m^2W(y)\big]}}=\pm\frac{e^{r_{uv}}}{\mathcal H}\,\arctan\!\big(e^{r_{uv}}\,t\big) .
\end{equation}
The square root in \eqref{eq:ydotsol} is real only where $m^2e^{2r_{uv}}W(y)\le \mathcal H^2$, so the warp factor acts as a potential, and the motion has turning points where $W(y)=\mathcal H^2e^{-2r_{uv}}/m^2$.
 
We impose that the particle  starts at rest in $y$, $\dot y(0)=0$, from an initial position  $y=y_0$. In this case, eq. \eqref{eq:hamiltonian} gives $\mathcal H^2 = m^2 e^{2r_{uv}} W(y_0)$, and $W(y)\le W(y_0)$ along the motion.\footnote{Inserting $\mathcal H^2=m^2e^{2r_{uv}}W(y_0)$ into \eqref{eq:ydotsol}, the expression under the square root becomes $P(y)\,m^2\big[W(y_0)-W(y)\big]$. Since $P>0$ for $y>y_c$, $\dot y$ is real only if $W(y)\le W(y_0)$, with equality only at the turning points, where $\dot y=0$. Equivalently, the kinetic term $\mathcal K\dot y^2$ is non-negative, so the particle can only reach values of $y$ where the potential $W$ does not exceed its initial value.} On all the consistent loci the warp factor is built from the increasing functions $h_I=y+q_I$, so for $h_I>0$ it satisfies $W'>0$, and the bound $W(y)\le W(y_0)$ becomes $y\le y_0$. Moreover, at $t=0$, where $\dot r=\dot y=0$, the $y$ equation of motion, $\mathcal E_y=0$ with $\mathcal E_y$ given in \eqref{eq:Ey} of Appendix~\ref{app:reom}, gives
\begin{equation} \label{eq:yddotat0}
\mathcal K\,\ddot y(0)=-\frac{m^2e^{4r_{uv}}\,W'(y_0)}{2\mathcal H^2}<0 ,
\end{equation}
so the particle starts moving towards the core, pushed by the ``force'' $-W'$. Furthermore, \eqref{eq:ydotsol} takes the form
\begin{equation}
\dot y^2=\frac{4\,e^{-2r_{uv}}}{(t^2+e^{-2r_{uv}})^2} \frac{P(y)\big[W(y_0)-W(y)\big]}{W(y_0)}.
\end{equation}
Since $W$ is monotonic, there is no turning point with $y<y_0$, and $\dot y<0$ for all $t>0$, until the core is reached. Then \eqref{eq:ydotsol} and \eqref{eq:yint} become
\begin{equation}\label{eq:yint0}
\begin{gathered}
\dot y=-\frac{2\,e^{-r_{uv}}}{t^2+e^{-2r_{uv}}}\sqrt{\frac{P(y)\big[W(y_0)-W(y)\big]}{W(y_0)}},\\
\int_{y(t)}^{y_0}\frac{\dd y}{2\sqrt{P(y)\big[W(y_0)-W(y)\big]}}=\frac{\arctan\!\big(e^{r_{uv}}\,t\big)}{\sqrt{W(y_0)}} .
\end{gathered}
\end{equation}
The right-hand side tends to $\pi/(2\sqrt{W(y_0)})$ as $t\to\infty$, so the total excursion in $y$ is finite. The integrand on the left is integrable both at $y_0$ and at the simple root $y_c$ of $P$. If the integral from $y_c$ to $y_0$ is larger than $\pi/(2\sqrt{W(y_0)})$, $y(t)$ approaches a limiting value $y_\infty\in(y_c,y_0)$ as the particle falls into the bulk. Otherwise the particle reaches the core in finite time, where the $z$ circle shrinks, and the motion has to be continued through the tip of the $(y,z)$ plane.

\subsection{Motion of a radially falling particle}

We now ask when eq.\eqref{eq:yint0}, which gives $y(t)$ only implicitly, can be integrated in closed form. Integrals of the form $\int\dd y/\sqrt{\mathcal P(y)}$, with $\mathcal P$ a polynomial, are elementary if $\mathcal P$ has degree one or two, elliptic if it has degree three or four, and hyperelliptic otherwise, in which case they cannot be expressed in terms of standard functions.

For generic charges, eq. \eqref{eq:yint0} falls into the last class. At the point $\mu^I=1$ the warp factor takes the form in eq. \eqref{eq:Wpoint}, so the integrand contains the nested square root $\sqrt{W(y_0)-W(y)}$, which makes the integral hyperelliptic (see Appendix~\ref{app:elliptic}). The nested root disappears when $h_J=h_K$. Then $W=(y+q)/g^2$ is linear in $y$, with $q\equiv q_J=q_K$. Since $W(y_0)-W(y)=(y_0-y)/g^2$, and writing
\begin{equation}\label{eq:Proots}
P=(y-y_c)(y-y_+)(y-y_-)\,,
\end{equation}
with $y_\pm$ the other two roots of $P$, \eqref{eq:yint0} becomes
\begin{equation}\label{eq:yintlinear}
\int_y^{y_0}\frac{\dd y'}{\sqrt{(y_0-y')(y'-y_c)(y'-y_+)(y'-y_-)}}=\frac{2\arctan\!\big(e^{r_{uv}}t\big)}{\sqrt{y_0+q}}\,,
\end{equation}
with a quartic under the square root, leading to an elliptic integral.

If $y_\pm$ are real\footnote{The case where they are complex is discussed in Appendix~\ref{app:elliptic}.}, with $y_0>y_c>y_+>y_-$, the integral \eqref{eq:yintlinear} can be inverted in terms of the Jacobi elliptic sine $\operatorname{sn}(u,k)$, as shown in Appendix~\ref{app:elliptic}. This gives
\begin{equation}\label{eq:ysolreal}
y(t)=\frac{y_0\,(y_c-y_-)+y_-\,(y_0-y_c)\,\operatorname{sn}^2\!\big(u(t),k\big)}{(y_c-y_-)+(y_0-y_c)\,\operatorname{sn}^2\!\big(u(t),k\big)}\, ,
\end{equation}
with
\begin{equation}\label{eq:ureal}
u(t)\equiv\sqrt{\frac{(y_0-y_+)(y_c-y_-)}{y_0+q}}\;\arctan\!\big(e^{r_{uv}}t\big)\,,\qquad
k^2=\frac{(y_0-y_c)(y_+-y_-)}{(y_0-y_+)(y_c-y_-)}\,.
\end{equation}
As required, $u(0)=0$ and $y(0)=y_0$. The function $\operatorname{sn}(u,k)$ behaves like $\sin u$, to which it reduces for $k=0$: as $u$ grows from $0$, it increases from $0$ to $1$. Correspondingly, $y$ decreases from $y_0$ and reaches the core $y=y_c$ when $\operatorname{sn}u=1$, that is at the value $u_c$ defined by
\begin{equation}\label{eq:uc}
\operatorname{sn}(u_c,k)=1\,,
\end{equation}
with $u_c=\pi/2$ for $k=0$. However, $u(t)$ does not grow indefinitely: as $t\to\infty$ it tends to the value $u(\infty)$ obtained by replacing $\arctan\to\pi/2$ in \eqref{eq:ureal}
\begin{equation}
u(\infty)=\frac{\pi}{2}\sqrt{\frac{(y_0-y_+)(y_c-y_-)}{y_0+q}}\,.
\end{equation}
The particle therefore reaches the core in finite time if and only if
\begin{equation}\label{eq:corecondition}
u(\infty)>u_c \, .
\end{equation}
In all cases $y(t)$ approaches $y_\infty$, given by \eqref{eq:ysolreal} at $u=u(\infty)$, as $t\to\infty$. If $u(\infty)<u_c$, the particle never reaches the core and $y_\infty>y_c$. If $u(\infty)=u_c$, it reaches the core only as $t\to\infty$, and $y_\infty=y_c$. If $u(\infty)>u_c$, it crosses the smooth core at the finite time where $u(t)=u_c$, and its motion is still given by \eqref{eq:ysolreal}. Indeed, in this case $y(t)$ oscillates between $y_c$, at odd multiples of $u_c$, and $y_0$, at even multiples of $u_c$, until it freezes at $y_\infty$.
This is the explicit form of the criterion stated below \eqref{eq:yint0}.

\subsubsection{$\mathcal N=4$ SYM}\label{sec:vacuum3}

For $q_I=0$ and $n=1$ one has $\tilde\Delta=1$ and $W=y/g^2$ at every point of $\text{S}^5$, while $P=y^2(y-1)$, so that $y_c=1$ and $y_\pm=0$, which implies $k=0$ as one can see from \eqref{eq:ureal}. With $y=\cosh^2\chi$, the metric \eqref{eq:5Dmetric} becomes $\mathrm{AdS}_5$ in $\mathrm{AdS}_3$ slicing, \begin{equation}
g^2\dd s_5^2=\dd\chi^2+\cosh^2\chi\,\dd s^2(\mathrm{AdS}_3)+\sinh^2\chi\,\dd z^2,
\end{equation}
and the core $y=1$ is the regular axis $\chi=0$. In this case $u(t)=\arctan(e^{r_{uv}}t)$ and $\operatorname{sn}(u,0)=\sin u$, so \eqref{eq:ysolreal} gives
\begin{equation}\label{eq:yvacuum}
y(t)=\frac{y_0\big(1+e^{2r_{uv}}t^2\big)}{1+y_0\,e^{2r_{uv}}t^2}\,.
\end{equation}
The particle moves monotonically from $y_0$ towards the end of the $y$-coordinate at $y=1$. It reaches $y=1$ only as $t\to\infty$, together with the Poincar\'e horizon of $\mathrm{AdS}_3$. The condition \eqref{eq:corecondition} is exactly saturated. This is the marginal case that separates the two behaviours above.

This vacuum motion reproduces the one studied in \cite{Fatemiabhari:2025cyy}, which uses the same $\mathrm{AdS}_3$ slicing of $\mathrm{AdS}_5$\footnote{The coordinates used here and in \cite{Fatemiabhari:2025cyy} are related by $\chi_{\rm here}=r_{\rm there}$, $r_{\rm here}=\rho_{\rm there}$, $z_{\rm here}=\psi_{\rm there}$ and $r_{uv,\,\rm here}=\rho_{0,\,\rm there}$.}. Both analyses consider a massive particle starting at rest in the two radial directions. The motion in the $\mathrm{AdS}_3$ factor is \eqref{eq:rsol} in both cases. In terms of $\chi$, \eqref{eq:yvacuum} reads
\begin{equation}\label{eq:Rvacuum}
\tanh \chi(t)=\tanh \chi_0\,\cos\!\big(\arctan(e^{r_{uv}}t)\big)\,,\qquad y_0=\cosh^2\!\chi_0\,,
\end{equation}
in agreement with \cite{Fatemiabhari:2025cyy}\footnote{In \cite{Fatemiabhari:2025cyy} this motion is given in equation~(4.37) of that paper, with $\pi/4$ in the argument of the sine; this does not satisfy their initial condition $r(t_0)=r_0$ (in their notation). With $\pi/2$ in place of $\pi/4$, as required by the initial condition, it becomes \eqref{eq:Rvacuum}.}. Note that $\chi$ cannot stay constant unless the particle sits on the axis, since $\ddot y(0)<0$ for $y_0>1$ by \eqref{eq:yddotat0}. The two setups differ in the choice of initial conditions. Indeed, in \cite{Fatemiabhari:2025cyy} both $\chi_0$ and $r_{uv}$ are taken large, so that the particle starts near the boundary of $\mathrm{AdS}_5$, whereas here $y_0$ is kept finite.

\subsubsection{$\mathcal N=(4,4)$ superconformal monodromy defect}\label{sec:defect3}

For $q_1=q_2=0$ the charges are fixed by the conical parameter. In the parametrisation of Appendix~\ref{app:parameters}, the non-degenerate solution of $q_1=q_2=0$ is $\mu_F=0$ and $g\mu_{F'}=4(n-1)/3$, which gives
\begin{equation}\label{eq:q3n}
q_3=1-\frac1n\,,\qquad y_c=\frac1n\,.
\end{equation}
Hence $q_3<1$ for every $n>0$, and $y_c$ is always a simple root of $P=y^2(y-y_c)$, so that $y_\pm=0$. We first consider the point $\mu^3=1$, where the warp factor is again $W=y/g^2$. Now $u(t)=\arctan(e^{r_{uv}}t)/\sqrt n$, and \eqref{eq:ysolreal} gives
\begin{equation}\label{eq:y44}
y(t)=\frac{y_0}{1+\big(n\,y_0-1\big)\sin^2\!\Big(\dfrac{1}{\sqrt n}\arctan\!\big(e^{r_{uv}}t\big)\Big)}\,,
\end{equation}
with $n\,y_0>1$ since $y_0>y_c$. For $n=1$ this reduces to the vacuum solution \eqref{eq:yvacuum}. The core is reached when the argument of the sine equals $u_c=\pi/2$, that is when $\arctan(e^{r_{uv}}t)=\tfrac\pi2\sqrt n$. Since the arctangent is bounded by $\pi/2$, as $t\to\infty$ the particle approaches
\begin{equation}\label{eq:yinf44}
y_\infty=\frac{y_0}{1+\big(n\,y_0-1\big)\sin^2\!\big(\tfrac{\pi}{2\sqrt n}\big)}\;\ge\;\frac1n
\end{equation}
for any $n$.

Two cases arise:
\begin{itemize}
\item for $n<1$, i.e.\ $q_3<0$, the particle reaches the core at the finite time
\begin{equation}\label{eq:tc44}
t_c=e^{-r_{uv}}\tan\!\Big(\frac{\pi}{2}\sqrt n\Big).
\end{equation}
Since the core is smooth, the particle then crosses it and moves to the opposite side of the $(y,z)$ plane, and its motion is still given by \eqref{eq:y44}. In fact, the coordinate $y(t)$ reaches the core when the argument of the sine equals an odd multiple of $\pi/2$, and returns to $y_0$, where $\dot y=0$, when it equals a multiple of $\pi$. Since the argument is bounded by $\pi/(2\sqrt n)$, these passes happen at the finite times
\begin{equation}
t_j=e^{-r_{uv}}\tan\!\Big(\frac{j\pi\sqrt n}{2}\Big)\,,\qquad 1\le j<\frac{1}{\sqrt n}\,,
\end{equation}
with odd $j$ corresponding to the core and even $j$ to $y_0$; if $1/\sqrt n$ is an integer, the last pass, $j=1/\sqrt n$, is reached only as $t\to\infty$. After the last pass, $y(t)$ freezes at $y_\infty$, \eqref{eq:yinf44}. For instance, for $1/4\le n<1$ the particle crosses the core once and freezes between $y_c$ and $y_0$, while it returns to $y_0$ only for $n<1/4$. The number of passes for each range of $n$ is summarised in Table~\ref{tab:passes}. { We should note that, as explained in Appendix \ref{app:stability}, for $n<1$ the trajectory is finely tuned and potentially unstable.}
\begin{table}[H]
\centering
\begin{tabular}{c|c|c}
Range of $n$ & Core crossings & Returns to $y_0$ \\
\hline
$ n\ge1$ & 0 & 0 \\
$ \frac{1}{4} \le n<1 $ & 1 & 0 \\
$ \frac{1}{9} \le n< \frac{1}{4} $ & 1 & 1 \\
$ \frac{1}{16} \le n< \frac{1}{9} $ & 2 & 1 \\
$ \frac{1}{25} \le n< \frac{1}{16} $ & 2 & 2 \\
$\vdots$ & $\vdots$ & $\vdots$
\end{tabular}
\caption{Number of times a non-rotating particle crosses the core and returns to $y_0$ before freezing at $y_\infty$, for the $\mathcal N=(4,4)$ defect.}
\label{tab:passes}
\end{table}

\item for $n>1$, i.e.\ $0<q_3<1$, the argument stays below $\pi/2$, and the particle approaches $y_\infty$ as $t\to\infty$, without reaching the core.
\end{itemize}
For $n=1$, \eqref{eq:tc44} gives $t_c\to\infty$ and \eqref{eq:yinf44} gives $y_\infty\to1$, reproducing the vacuum behaviour of Section~\ref{sec:vacuum3}. The vacuum is the common limit of the two cases.
The behaviour is therefore entirely controlled by the conical parameter, and not by the starting point $y_0$. The particle reaches the core in finite time if and only if $n<1$. The vacuum, $n=1$, is the marginal case.

Since $q_1=q_2=0$, the largest charge is $q_3$ for $n>1$, so that the point $\mu^3=1$ is stable, while for $n<1$ it is unstable and the stable geodesics lie on the arc $\mu^3=0$, which is marginally stable (Appendix~\ref{app:stability}). In the arc, the warp factor $W=\sqrt{y(y+q_3)}/g^2$ is not linear, and \eqref{eq:yint0} gives $t(y)$ in terms of elliptic integrals of the first and third kind, which cannot be inverted to give $y(t)$ explicitly.

\subsection{The freezing of $y$}\label{sec:freezing}

In this subsection we explain why $y(t)$ appears to stop evolving at late times, even though $\mathcal H$ is conserved. We show that this is not due to dissipation, but to the particle approaching the Poincar\'e horizon.

The key point is that $t$ is not a good clock near the horizon. By virtue of eq.~\eqref{eq:rsol}, the particle approaches the Poincar\'e horizon as $t\to\infty$. As it happens for an object falling into a black hole seen from outside, any motion it still has there looks frozen in $t$. This is what happens to $y$. In fact,  $y(t)$ generically tends to a value $y_\infty$ which is not a turning point, since $W(y_\infty)<W(y_0)$, so the particle is still moving in $y$ when it reaches the horizon. To see this explicitly, we describe the motion in terms of the proper time in $\mathrm{AdS}_3$,
\begin{equation}\label{eq:sigma}
\sigma\equiv\arctan\!\big(e^{r_{uv}}t\big)\,,\qquad \dd\sigma=\sqrt{e^{2r}-\dot r^2}\,\dd t=e^{-r_{uv}}\,e^{2r}\,\dd t\,,
\end{equation}
which is the arctangent appearing in \eqref{eq:yint0}. As $t$ goes from $0$ to $\infty$, $\sigma$ only goes from $0$ to $\pi/2$. The particle reaches the Poincar\'e horizon in a finite proper time. In terms of $\sigma$, eq.~\eqref{eq:yint0} becomes
\begin{equation}\label{eq:ysigma}
\mathcal K\Big(\frac{\dd y}{\dd\sigma}\Big)^2+\frac{W(y)}{W(y_0)}=1\,,
\end{equation}
the energy conservation of a one-dimensional particle with potential $W(y)/W(y_0)$, without dissipation. The velocity $\dd y/\dd\sigma$ vanishes only at the turning point $y=y_0$ (it also vanishes formally at the core, but this is a coordinate effect, see Appendix~\ref{app:parameters}). Since $\dot y=e^{-r_{uv}}e^{2r}\,\dd y/\dd\sigma\to0$ as $t\to\infty$ while $\dd y/\dd\sigma$ stays finite, the motion is cut off at $\sigma=\pi/2$ and $y$ appears stuck at $y_\infty=y(\sigma=\pi/2)$.

In the examples of Sections~\ref{sec:vacuum3} and~\ref{sec:defect3} the motion in $\sigma$ is explicit. Defining $n\,y=\cosh^2\chi$, \eqref{eq:y44} reads
\begin{equation}
\tanh\chi(\sigma)=\tanh\chi_0\,\cos\!\left( \frac{\sigma}{\sqrt n} \right)\,,\qquad n\,y_0=\cosh^2\chi_0\,,\label{kun}
\end{equation}
which for $n=1$ reduces to the $\mathcal N=4$ motion \eqref{eq:Rvacuum}. This is an oscillation of period $2\pi\sqrt n$, in which the particle first reaches the core at $\sigma_c=\tfrac{\pi}{2}\sqrt n$, corresponding to $u=u_c$. Since $t$ only covers $\sigma\in[0,\pi/2)$, the core is reached before the horizon only if $\sigma_c<\pi/2$, that is for $n<1$, in which case it is crossed at least once, and the whole period is completed only for $n<1/16$ (see Table~\ref{tab:passes}). For $n=1$ the core is reached only as $t\to\infty$, and for $n>1$ the particle crosses the horizon before reaching it. In all cases $y(t)\to y_\infty=y(\sigma=\pi/2)$, given in \eqref{eq:yinf44}, the value at which the particle, still moving, crosses the Poincar\'e horizon. Beyond it, in global $\mathrm{AdS}_3$, the oscillation continues for all $\sigma$.~\\

We have now studied the motion for the $r(t)$ coordinate--see eq.(\ref{eq:req}) and for the $y(t)$-coordinate in eq.(\ref{eq:yint0}). We now calculate the Krylov spread complexity associated with these geodesics, using the proposal of \cite{Caputa:2024sux}.

\section{Covariant prescription for the holographic Krylov complexity}\label{sec:section4}

The idea that the growth of complexity has a gravitational dual given by a \emph{momentum} goes back to Susskind \cite{Susskind:2018tei}. He argued that the tendency of objects to fall in a gravitational field reflects the tendency of complexity to increase. Barb\'on, Mart\'{\i}n-Garc\'{\i}a and Sasieta made this precise for the complexity-equals-volume prescription. They showed that the rate of change of the extremal volume equals a suitably defined infall momentum (the {momentum/complexity duality}) \cite{Barbon:2019tuq}. They proved it in general using the momentum constraint of general relativity \cite{Barbon:2020olv}, and generalised it to include purely gravitational contributions \cite{Barbon:2020uux}. For Krylov spread complexity, Caputa, Chen, McDonald, Sim\'on and Strittmatter \cite{Caputa:2024sux} showed that for states excited by local operators in 2d CFTs, the rate of spread complexity equals the radial momentum of the dual particle in AdS$_3$, measured in the proper radial distance. On the other hand, Li and Tian \cite{Li:2025fqz} reinterpreted spread complexity as the energy of the bulk particle measured by an observer, and its rate as the radial momentum measured by the same observer.

In the proposal of \cite{Caputa:2024sux} one writes $\dot{C}_K(t)=-\epsilon^{-1}p_\rho$.
Here $p_\rho=\partial\mathcal L/\partial\dot\rho$ is canonically conjugate to a \emph{proper} radial coordinate $\rho$ (with $g_{\rho\rho}=1$) and $\epsilon=e^{-r_{uv}}$ is the UV regulator of the state. A canonical momentum is a component of a covariant vector. In fact, under $\rho\to\tilde\rho(\rho)$ it transforms as $p_{\tilde\rho}=p_\rho\,d\rho/d\tilde\rho$. The prescription therefore works only after the special chart  (proper coordinate) $\rho$ has been chosen. This choice is unambiguous only when the probe moves along a single direction whose metric component can be set to one. In top-down backgrounds the probe generically also moves along internal directions \cite{Fatemiabhari:2025poq, Fatemiabhari:2026goj,Fatemiabhari:2026rob}. There, the proper momentum is not defined by a coordinate choice alone, and different reasonable chain-rule definitions are not manifestly equivalent.

Our proposal starts by considering a static background with time-like Killing vector $\xi=\partial_t$, $N^2\equiv-\xi\!\cdot\!\xi$:
\begin{equation}
d s^2=-N^2(x)\,d t^2+g_{ab}(x)\,d x^a d x^b ,
\nonumber
\end{equation}
Choosing the coordinate $t$ to parametrise the geodesic of the falling probe we have
\begin{equation}
S=-m\!\int\!d t\,\sqrt{N^2-g_{ab}\dot x^a\dot x^b}\,,\qquad p_a=\frac{\partial\mathcal L}{\partial\dot x^a}=\frac{m\,g_{ab}\dot x^b}{\sqrt{N^2-g_{ab}\dot x^a\dot x^b}} .
\label{eq:setup}
\end{equation}
The full momentum satisfies $g^{\mu\nu}p_\mu p_\nu=-m^2$ and does not carry dynamical information. We therefore use the projector onto the space orthogonal to the static observer $u^\mu=\frac{\xi^\mu}{N}$, we have $h^{\mu\nu}=g^{\mu\nu}+u^\mu u^\nu$, whose spatial block is the inverse $h^{ab}$ of the spatial part of the metric. We propose
\begin{equation}
\boxed{\;\dot{C}_K(t)=-\frac{L}{\epsilon}\,p,\qquad p\equiv \pm\sqrt{h^{ab}p_a p_b}\;}
\label{eq:proposal}
\end{equation}
The sign is fixed by the direction of motion, with $p<0$ for infall. This is the choice required in this work. 
The quantity $\sqrt{h^{ab}p_a p_b}$ is a scalar for every diffeomorphism of the spatial coordinates, including those mixing radial and internal directions. 
Our proposal in eq.(\ref{eq:proposal}) is an extension of that in \cite{Caputa:2024sux}. We do not present here a defect CFT Hilbert space Krylov basis or survival amplitude.

Using the conserved energy $E=\frac{mN^2}{\sqrt{N^2-g_{ab}\dot x^a\dot x^b}}$, it takes the form
\begin{equation}
h^{ab}~p_a ~p_b=\frac{m^2\,g_{ab}\dot x^a\dot x^b}{N^2-g_{ab}\dot x^a\dot x^b}=\frac{E^2}{N^2}-m^2=m^2\sinh^2\!\hat{\chi} ,
\label{eq:identity}
\end{equation}
with $\hat{\chi}$ the rapidity of the probe relative to the static observer. Eq.~\eqref{eq:proposal} is thus the momentum measured by that observer, in the spirit of \cite{Li:2025fqz}. The analysis of general initial data in global AdS$_3$ in \cite{arXiv:2611.32427} exposes limitations of the proper radial momentum prescription. Our proposal addresses spatial coordinate covariance. Its validity for generic states requires a separate boundary Krylov calculation.

Let us see how our prescription recovers the proper-momentum result. Consider  Poincar\'e AdS in the $v$-coordinate.
\begin{equation}
d s^2=\frac{\tilde{L}^2}{v^2}\left(-d t^2+d v^2+d\vec x^{\,2}\right).\nonumber
\end{equation}
We have $N=\frac{\tilde{L}}{v}$, $h^{vv}=\frac{v^2}{\tilde{L}^2}$, and a probe with $\vec x$ fixed has Lagrangian and momentum given by,
\begin{equation}
\mathcal L=-\frac{m\tilde{L}}{v}\sqrt{1-\dot v^2},\qquad p_v=\frac{m\tilde{L}\,\dot v}{v\sqrt{1-\dot v^2}},\qquad E=\frac{m\tilde{L}}{v\sqrt{1-\dot v^2}} .
\end{equation}
$p_v$ is not the proper momentum, and $\dot{C}_K\propto p_v$ would give the wrong answer. The covariant quantity is
\begin{equation}
p=\sqrt{h^{vv}p_v~p_v}=\frac{v}{\tilde{L}}|p_v|=\frac{m|\dot v|}{\sqrt{1-\dot v^2}} .
\end{equation}
Releasing the particle from rest at $v=\epsilon$ gives $E=\frac{m\tilde{L}}{\epsilon}$. A short calculation shows that the solution to the equation of motion  is $v(t)^2=\epsilon^2+t^2$. Hence, using \eqref{eq:identity},
\begin{equation}
p=-\sqrt{\frac{E^2v^2}{\tilde{L}^2}-m^2}=-\frac{m\,t}{\epsilon},\qquad \dot{C}_K=\frac{\tilde{L} m\,t}{\epsilon^2},\qquad C_K(t)=\frac{\tilde{L} m\,t^2}{2\epsilon^2}.
\end{equation}
This coincides with the proper-momentum computation of \cite{Caputa:2024sux}. For any reparametrisation $v\to w(v)$, $p_w=p_v~\frac{d v}{d w} $ and $h^{ww}=h^{vv}(\frac{d w}{d v})^2$, so $h^{ww}p_w~p_w=h^{vv}~p_v~p_v$. The proper coordinate is the chart in which the canonical momentum and the invariant coincide and eq. \eqref{eq:proposal} gives the same result in any chart.

With this prescription, one can also recover  the quiver results of \cite{Fatemiabhari:2025poq, Fatemiabhari:2026goj, Fatemiabhari:2026rob}. In that case, the particle moves along two or more directions.
Also, when the probe moves along an isometric direction with a conserved charge (for example, angular momentum on a sphere, or momentum along $\vec x$), $\sqrt{h^{ab}~p_a~p_b}$ is non-zero at the release time, which is incompatible with $\dot{C}_K(0)=0$. The definition given in eq.(\ref{eq:proposal}) then extends naturally. One projects the momentum orthogonally to the Killing directions whose charges label the state. In a Lagrangian language this is equivalent to a Routhian reduction proposed in \cite{Chatzis:2026ekd,Chatzis:2026oou}. This extension is not needed in the present work and we discuss it elsewhere.

We now calculate the (covariant) momentum in eq.\eqref{eq:proposal} and use the prescription of \cite{Caputa:2024sux} to find the complexity.

\subsection{Computing the momentum}

We now evaluate the invariant spatial momentum introduced in
eq. \eqref{eq:proposal}, making explicit its relation to the generalised proper-distance prescription of \cite{Fatemiabhari:2026rob}. We set the dimensionful constant in eq.\eqref{eq:Wpoint} $g=\frac1L=1$.
On a consistent fixed-angle geodesic the relevant part of the
metric \eqref{eq:10Dexplicit} is
\begin{equation}\label{eq:momentum-reduced-metric}
\dd s^2=W(y)\big[-e^{2r}\dd t^2+\dd r^2+\mathcal K(y)\dd y^2\big],
\qquad \mathcal K=\frac1{4P(y)}.
\end{equation}
The lapse and inverse spatial metric therefore satisfy
\begin{equation}
N^2=W e^{2r},\qquad h^{rr}=\frac1W,\qquad
h^{yy}=\frac1{W\mathcal K}.
\end{equation}
Using the canonical momenta \eqref{eq:momenta} and the conserved
Hamiltonian \eqref{eq:hamiltonian}, we obtain
\begin{align}
\mathsf p^2&:=h^{ab}p_ap_b
=\frac{p_r^2}{W}+\frac{p_y^2}{W\mathcal K}
=\frac{m^2(\dot r^2+\mathcal K\dot y^2)}
{e^{2r}-\dot r^2-\mathcal K\dot y^2}
=\frac{\mathcal H^2e^{-2r}}{W(y)}-m^2.
\label{eq:momentum-invariant-41}
\end{align}
We choose $p_{\rm eff}=-\mathsf p$ for the falling solution
($t>0$), with the minus sign chosen to match the proper-momentum
convention of \cite{Caputa:2024sux}. Thus
\begin{equation}\label{eq:pVposition}
\boxed{\displaystyle p_{\rm eff}(t)=-\sqrt{
\frac{\mathcal H^2e^{-2r(t)}}{W(y(t))}-m^2}.}
\end{equation}
The reader can check that this result reproduces exactly the one obtained following the  procedure in Section 3.2 of
\cite{Fatemiabhari:2026rob}.
Using eq.\eqref{eq:rsol}  we obtain
\begin{equation}\label{eq:pV}
p_{\rm eff}=-\sqrt{\frac{\mathcal H^2
(t^2+e^{-2r_{uv}})}{W(y(t))}-m^2}.
\end{equation}
Together with the initial condition
$\mathcal H=m e^{r_{uv}}\sqrt{W(y_0)}$, we have 
\begin{equation}\label{eq:pV0}
\boxed{\displaystyle
p_{\rm eff}(t)=-m\sqrt{\frac{W(y_0)}{W(y(t))}
\big(1+e^{2r_{uv}}t^2\big)-1}.}
\end{equation}
An instructive exact decomposition is obtained in an orthonormal
spatial frame:
\begin{align}
p_{\hat r}&=\frac{p_r}{\sqrt W}
=-m e^{r_{uv}}t\sqrt{\frac{W(y_0)}{W(y(t))}},
\notag\\
p_{\hat y}^{}&=\frac{p_y}{\sqrt{W\mathcal K}}
=\text{sign}({\dot{y}})~  m \sqrt{\left(\frac{W(y_0)}{W(y(t))}-1\right)},
\qquad p_{\rm eff}^2=p_{\hat r}^2+p_{\hat y}^2.
\label{eq:momentum-components-41}
\end{align}
In other words, the complete proper-distance momentum \cite{Fatemiabhari:2025poq,Fatemiabhari:2026goj} and the covariant prescription presented here agree. Had we used the {AdS radial component alone} \cite{Caputa:2024sux} to define the momentum, this would omit the second genuinely dynamical contribution. At a core crossing the $y$ coordinate is degenerate, but its norm is regular.

If $y(t)\to y_\infty$ and $W(y_\infty)$ is finite and positive,
\begin{equation}\label{eq:pVlate}
p_{\rm eff}(t)=-m\,e^{r_{uv}}t\sqrt{\frac{W(y_0)}
{W(y_\infty)}}+O(1),\qquad t\to\infty.
\end{equation}
For the regular $\mu^3=1$ defect family considered below, this
asymptotic formula applies whether or not the particle has crossed
the core.

The two cases with a double root of $P$, discussed below, are elementary, since then $k=0$, $\operatorname{sn}u=\sin u$ and $u_c=\pi/2$.

\subsubsection{$\mathcal N = 4$ SYM}

Inserting eq.~\eqref{eq:yvacuum} into eq.~\eqref{eq:pV0}, we find
\begin{equation}\label{eq:pVvacuum}
p_{\rm eff}=-m\sqrt{y_0}\;e^{r_{uv}}\,t\,.
\end{equation}
Using eq.~ \eqref{eq:rsol}, $1+e^{2r_{uv}}t^2=e^{2(r_{uv}-r)}$, the momentum can be written in terms of the position alone,
\begin{equation}\label{eq:pVvacuumy}
p_{\rm eff}=-m\sqrt{\frac{y_0}{y}\,e^{2(r_{uv}-r)}-1}\,.
\end{equation}
With $y_0=\cosh^2\chi_0$, the slope is $m\,e^{r_{uv}}\cosh\chi_0$, where $e^{r_{uv}}\cosh\chi_0$ is the warp factor of the boundary time at the starting point. In fact, equation \eqref{eq:pVvacuum} displays the linear growth of the momentum of a particle falling from rest in $\mathrm{AdS}$, expressed in the $\mathrm{AdS}_3$ slicing. In \cite{Fatemiabhari:2025cyy} the momentum is written as a function of the position. Equation~(4.49) of \cite{Fatemiabhari:2025cyy} is our eq.\eqref{eq:pVposition} for the vacuum, \textit{i.e.} $q_I=0$ and $n=1$. The version for a particle starting at rest,  equation~(4.50) in \cite{Fatemiabhari:2025cyy}, is our eq. \eqref{eq:pVvacuumy}. Their numerical plot, for a small initial velocity in $\chi$, shows an approximately linear growth. Our eq. \eqref{eq:pVvacuum} shows that for a particle starting at rest the growth is exactly linear.

For $\chi_0=0$ the particle sits on the axis, and \eqref{eq:pVvacuum} reduces to the pure $\mathrm{AdS}_3$ result in Poincar\'e coordinates, $p_{\rm eff}=-m\,e^{r_{uv}}t$, which is eq.~(4.51) of \cite{Fatemiabhari:2025cyy}.

Finally, \eqref{eq:pV}--\eqref{eq:pVlate} hold for any $W(y)$, so they also cover $q_I\neq0$ and $n\neq1$. There the growth is linear only at late times. In the vacuum it is exactly linear at all times.

Compared with \cite{Fatemiabhari:2025cyy}, the new results are the closed-form momentum \eqref{eq:pVvacuum} of a particle falling from rest, which grows exactly linearly with slope $m\,e^{r_{uv}}\cosh\chi_0$ even though $\chi$ is not constant, and its extension \eqref{eq:pV}--\eqref{eq:pVlate} to the defect solutions.

\subsubsection{$\mathcal N=(4,4)$ superconformal monodromy defect}

Inserting  the solution for $y(t)$ in eq.\eqref{eq:y44} into eq. \eqref{eq:pV0}, we obtain
\begin{equation}\label{eq:pV44}
p_{\rm eff}=-m\sqrt{\bigg[1+\big(n\,y_0-1\big)\sin^2\!\Big(\frac{1}{\sqrt n}\arctan\!\big(e^{r_{uv}}t\big)\Big)\bigg]\Big(1+e^{2r_{uv}}t^2\Big)-1}\;.
\end{equation}
For $n=1$ \eqref{eq:pV44} reduces to \eqref{eq:pVvacuum}. For $n\neq1$ the growth is no longer exactly linear, and the two cases found above behave differently:
\begin{itemize}
\item for $n<1$, \eqref{eq:pV44} holds for $0\le t\le t_c$, when the particle reaches the core. There the sine equals $1$, and $p_{\rm eff}$ takes the finite value
\begin{equation}\label{eq:pVtc}
p_{\rm eff}(t_c)=-m\sqrt{\frac{n\,y_0}{\cos^2\!\big(\tfrac\pi2\sqrt n\big)}-1}\,,
\end{equation}
where we used \eqref{eq:tc44}. Since the core is smooth, the particle then crosses it, moving to the opposite side of the $(y,z)$ plane, and equation \eqref{eq:pV44}, with the continuation of \eqref{eq:y44}, still gives $|p_{\rm eff}|$ for $t>t_c$;
\item for $n>1$, the sine tends to $\sin\!\big(\tfrac{\pi}{2\sqrt n}\big)$. At late times eq. \eqref{eq:pV44}, together with eq.(\ref{eq:yinf44}) gives,
\begin{equation}\label{eq:pVlate44}
p_{\rm eff}\simeq-m\,e^{r_{uv}}\,t\,\sqrt{1+\big(n\,y_0-1\big)\sin^2\!\Big(\frac{\pi}{2\sqrt n}\Big)}=-m\,e^{r_{uv}}\,t\,\sqrt{\frac{y_0}{y_\infty}}\qquad(t\to\infty)\,.
\end{equation}

The slope of $|p_{\rm eff}|$ differs from the vacuum one, $m\,e^{r_{uv}}\sqrt{y_0}$, by the factor $1/\sqrt{y_\infty}$. Since $\sin x/x>2/\pi$ for $0<x<\pi/2$, one has $n\sin^2\!\big(\tfrac{\pi}{2\sqrt n}\big)>1$ for $n>1$, which implies $1/n<y_\infty<1$. The late-time slope is therefore larger than in the vacuum.
\end{itemize}
For $n=1$, $t_c\to\infty$ and \eqref{eq:pVtc} diverges, while the late-time slope in \eqref{eq:pVlate44} becomes $m\,e^{r_{uv}}\sqrt{y_0}$, since $y_\infty\to1$. Hence, both cases reduce to the exactly linear growth \eqref{eq:pVvacuum} of the vacuum.

Finally, we give the behaviour of \eqref{eq:pV44} at early and late times, for any $n$. At early times
\begin{equation}\label{eq:pV44early}
\begin{split}
p_{\rm eff}=-m\,\bigg[&\sqrt{\frac{n y_0+n-1}{n}}\;e^{r_{uv}}t+\frac{(n-1)(n y_0-1)}{6\,n^{3/2}\sqrt{n y_0+n-1}}\;e^{3r_{uv}}t^3\\
&-\frac{(n-1)(n y_0-1)\big[3n y_0(11n+1)+(n-1)(28n+3)\big]}{360\,n^{5/2}\,(n y_0+n-1)^{3/2}}\;e^{5r_{uv}}t^5+O\big(t^7\big)\bigg],
\end{split}
\end{equation}
while at late times, with $s\equiv\sin\!\big(\tfrac{\pi}{2\sqrt n}\big)$, $c\equiv\cos\!\big(\tfrac{\pi}{2\sqrt n}\big)$ and $y_\infty$ given in \eqref{eq:yinf44},
\begin{equation}\label{eq:pV44late}
\begin{split}
p_{\rm eff}=-m\,\bigg[&\sqrt{\frac{y_0}{y_\infty}}\;e^{r_{uv}}t-(n y_0-1)\,s\,c\,\sqrt{\frac{y_\infty}{n\,y_0}}\\
&+\frac{(n y_0-1)\big[(n-1)\,y_0\,s^2+y_\infty\,c^2\big]\sqrt{y_\infty}}{2\,n\,y_0^{3/2}}\;\frac{e^{-r_{uv}}}{t}+O\big(t^{-2}\big)\bigg].
\end{split}
\end{equation}
The initial slope of $|p_{\rm eff}|$ is $m\,e^{r_{uv}}\sqrt{(n y_0+n-1)/n}$, and the leading late-time term reproduces \eqref{eq:pVlate44}. For $n=1$, where $s=1$, $c=0$ and $y_\infty=1$, all the corrections in equations \eqref{eq:pV44early} and \eqref{eq:pV44late} vanish and both expansions reduce to eq.\eqref{eq:pVvacuum}.

\begin{figure}[!htbp]
\centering
\includegraphics[width=1\textwidth,trim=0 442 7 2,clip]{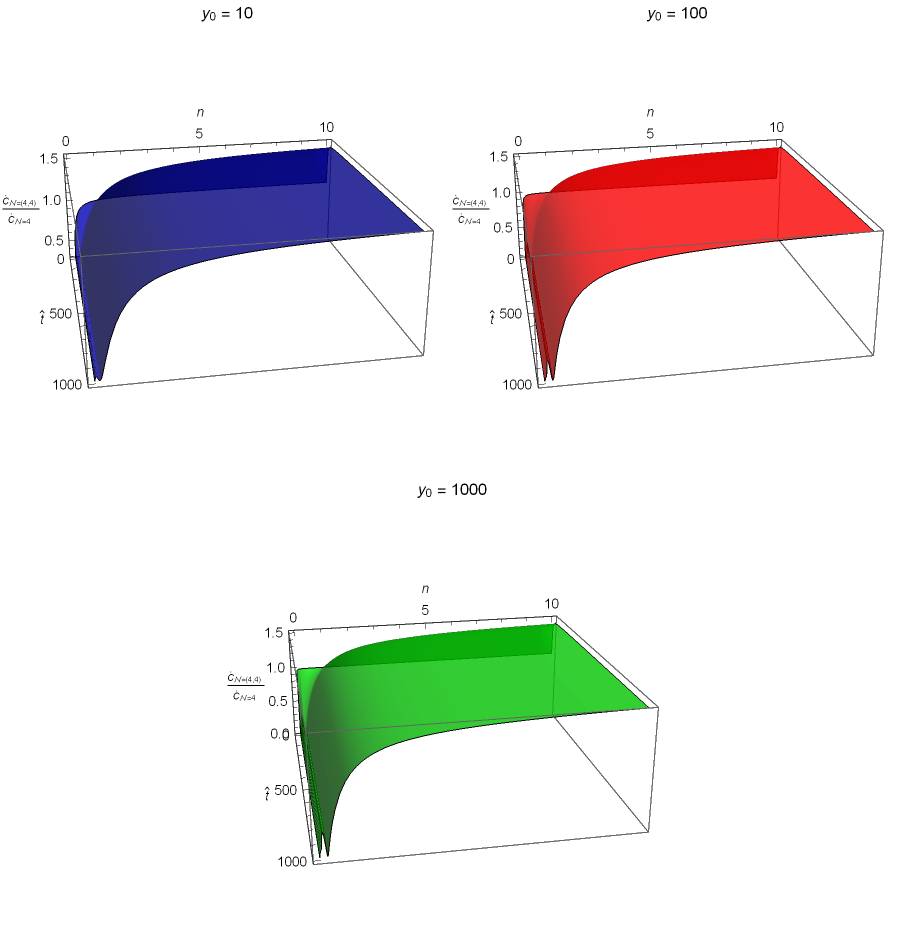}\par\vspace{2pt}
\includegraphics[width=1\textwidth,trim=0 266 7 50,clip]{PlotratioCdot.pdf}\par\vspace{6pt}
\includegraphics[width=1\textwidth,trim=0 214 7 229,clip]{PlotratioCdot.pdf}\par\vspace{2pt}
\includegraphics[width=1\textwidth,trim=0 38 7 279,clip]{PlotratioCdot.pdf}
\caption{Ratio $\dot C_{\mathcal N=(4,4)}/\dot C_{\mathcal N=4}$ of the complexity rates, eq.~\eqref{eq:ratio44}, as a function of the rescaled time $\hat t=e^{r_{uv}}t\in[0,1000]$ and $n$, for $y_0=10$, $100$ and $1000$. Only $n\ge1/y_0$ is shown, since $n\,y_0>1$. The dips and hills for $n<1$ are shown in Figure~\ref{fig:ratioCdotsmalln}.}
\label{fig:ratioCdot}
\end{figure}

\begin{figure}[!htbp]
\centering
\includegraphics[width=0.8\textwidth,trim=0 3 7 1,clip]{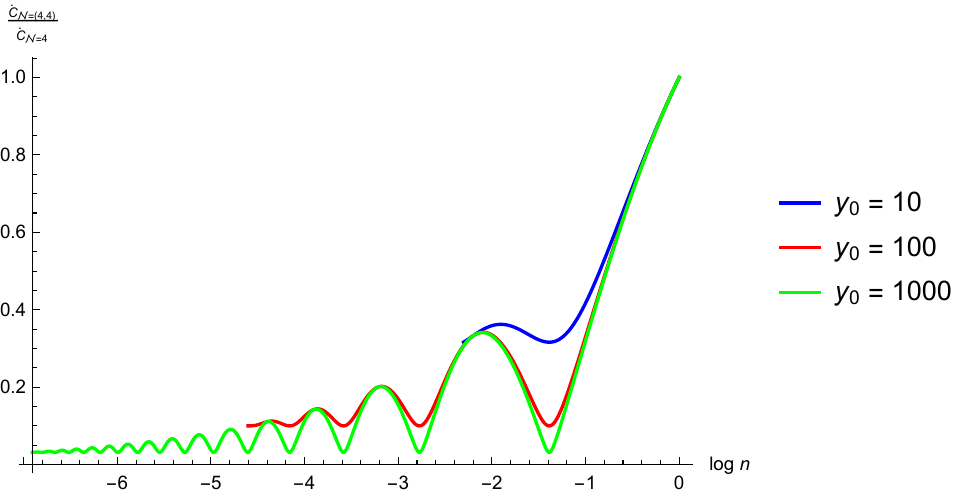}
\caption{Ratio $\dot C_{\mathcal N=(4,4)}/\dot C_{\mathcal N=4}$, eq.~\eqref{eq:ratio44}, at late times, $\hat t=1000$, as a function of $\log n$ for $1/y_0\le n\le1$ and $y_0=10$, $100$ and $1000$; each curve starts at $n=1/y_0$, since $n\,y_0>1$.}
\label{fig:ratioCdotsmalln}
\end{figure}

Dividing eq.~\eqref{eq:pV44} by eq.~ \eqref{eq:pVvacuum}, at the same $m$, $y_0$ and $r_{uv}$, gives the ratio of the complexity rates of the $\mathcal N=(4,4)$ defect and of $\mathcal N=4$ SYM. In terms of the rescaled time $\hat t\equiv e^{r_{uv}}\,t$, it reads
\begin{equation}\label{eq:ratio44}
\frac{\dot C_{\mathcal N=(4,4)}}{\dot C_{\mathcal N=4}}=\frac{1}{\sqrt{y_0}\,\hat t}\sqrt{\bigg[1+\big(n\,y_0-1\big)\sin^2\!\Big(\frac{1}{\sqrt n}\arctan\hat t\Big)\bigg]\Big(1+\hat t^{\,2}\Big)-1}\;,
\end{equation}
which equals $1$ for $n=1$. From eqs.~\eqref{eq:pV44early} and \eqref{eq:pV44late}, the above quotient at early and late times behaves as
\begin{align}
\frac{\dot C_{\mathcal N=(4,4)}}{\dot C_{\mathcal N=4}}&=\sqrt{\frac{n y_0+n-1}{n\,y_0}}\left[1+\frac{(n-1)(n y_0-1)}{6n\,(n y_0+n-1)}\,\hat t^{\,2}+O\big(\hat t^{\,4}\big)\right], \label{eq:ratio44early}\\
\frac{\dot C_{\mathcal N=(4,4)}}{\dot C_{\mathcal N=4}}&=\frac{1}{\sqrt{y_\infty}}-\frac{(n y_0-1)\,s\,c\,\sqrt{y_\infty}}{\sqrt n\,y_0}\,\frac{1}{\hat t}+O\big(\hat t^{\,-2}\big). \label{eq:ratio44late}
\end{align}
The initial ratio, $\sqrt{1+(n-1)/(n y_0)}$, tends to $1$ for large $y_0$. The late-time ratio, $1/\sqrt{y_\infty}$, is fixed by the value at which $y$ freezes (the vacuum particle freezes at $y_\infty=1$), and is independent of $y_0$ at large $y_0$. Since $y_\infty\ge1/n$, it lies between $1$ and $\sqrt n$ for $n>1$ (see below  eq.\eqref{eq:pVlate44}) and below $\sqrt n$ for $n<1$. In consequence, at late times the defect complexity grows faster than in $\mathcal N=4$ SYM for $n>1$ and slower for $n<1$. We plot eq. \eqref{eq:ratio44} in Figure~\ref{fig:ratioCdot}. On the interval shown it is close to its late-time value almost everywhere. It shows a plateau above $1$ for $n>1$ and, for $n<1$, a sequence of dips at, and hills near, $n=1/j^2$, where the last pass of Table~\ref{tab:passes}, $j=1/\sqrt n$, is reached only as $t\to\infty$. For even $j$ the particle ends at $y_\infty=y_0$, and the ratio dips to $1/\sqrt{y_0}$. For odd $j\ge3$ it ends at $y_\infty=y_c=1/n$, and the ratio has a small hill of height close to $\sqrt n$, which shrinks as $n\to0$. In Figure~\ref{fig:ratioCdot} these features are squeezed into a narrow strip near $n=0$, so we show them separately in Figure~\ref{fig:ratioCdotsmalln}, at late times and as a function of $\log n$.

We now consider the second derivative of the complexity. Since $\dot C_K=-p_{\rm eff}/\epsilon$ with $\epsilon=e^{-r_{uv}}$, the vacuum result \eqref{eq:pVvacuum} gives a constant $\ddot C_{\mathcal N=4}=m\sqrt{y_0}\,e^{2r_{uv}}$. Differentiating eq. \eqref{eq:pV44} with respect to $t$ gives, for any $\hat t= e^{r_{uv} }~t$,
\begin{equation}\label{eq:ratioddot44}
\frac{\ddot C_{\mathcal N=(4,4)}}{\ddot C_{\mathcal N=4}}=\frac{\hat t\,\bigg[1+\big(n\,y_0-1\big)\sin^2\!\Big(\dfrac{\arctan\hat t}{\sqrt n}\Big)\bigg]+\dfrac{n\,y_0-1}{2\sqrt n}\,\sin\!\Big(\dfrac{2\arctan\hat t}{\sqrt n}\Big)}{\sqrt{y_0\bigg\{\bigg[1+\big(n\,y_0-1\big)\sin^2\!\Big(\dfrac{\arctan\hat t}{\sqrt n}\Big)\bigg]\Big(1+\hat t^{\,2}\Big)-1\bigg\}}}\,.
\end{equation}
Like eq.~\eqref{eq:ratio44}, it equals $1$ for $n=1$. Expanding eq.~\eqref{eq:ratioddot44} at early and late times it behaves as
\begin{align}
\frac{\ddot C_{\mathcal N=(4,4)}}{\ddot C_{\mathcal N=4}}&=\sqrt{\frac{n y_0+n-1}{n\,y_0}}\left[1+\frac{(n-1)(n y_0-1)}{2n\,(n y_0+n-1)}\,\hat t^{\,2}+O\big(\hat t^{\,4}\big)\right], \label{eq:ratioddot44early}\\
\frac{\ddot C_{\mathcal N=(4,4)}}{\ddot C_{\mathcal N=4}}&=\frac{1}{\sqrt{y_\infty}}-\frac{(n y_0-1)\big[(n-1)\,y_0\,s^2+y_\infty\,c^2\big]\sqrt{y_\infty}}{2\,n\,y_0^{2}}\,\frac{1}{\hat t^{\,2}}+O\big(\hat t^{\,-3}\big). \label{eq:ratioddot44late}
\end{align}

\begin{figure}[!htb]
\centering
\includegraphics[width=1\textwidth,trim=0 442 7 2,clip]{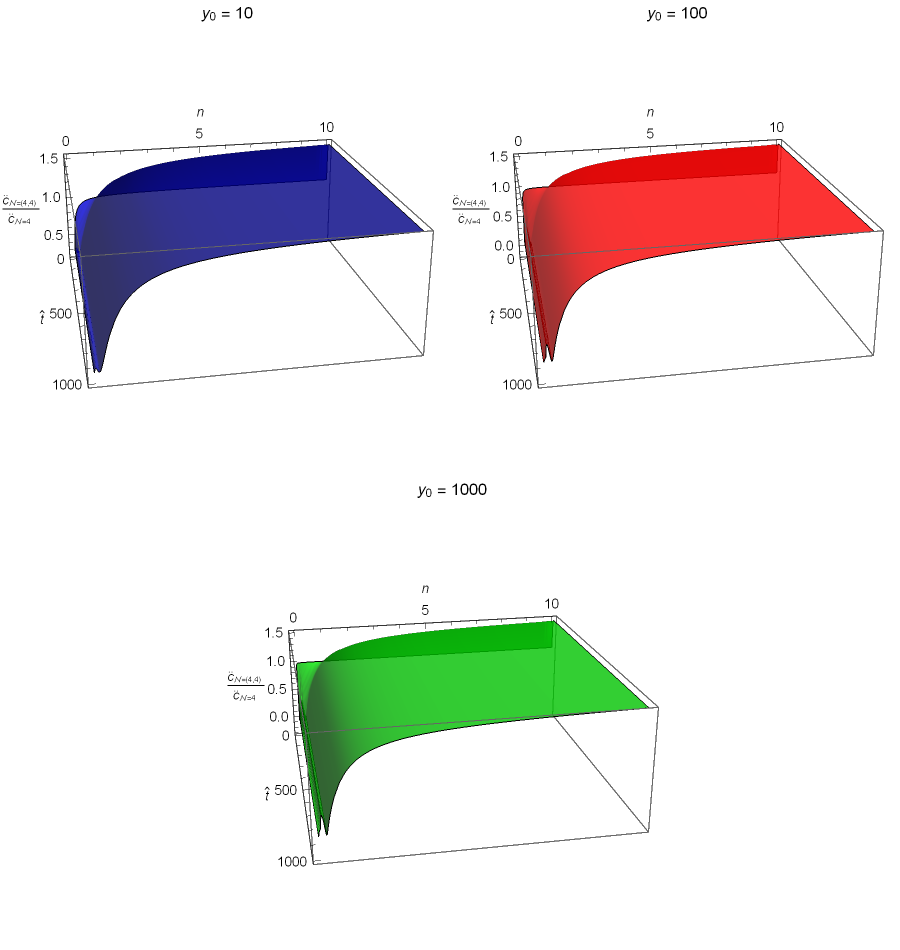}\par\vspace{2pt}
\includegraphics[width=1\textwidth,trim=0 266 7 50,clip]{PlotratioCddot.pdf}\par\vspace{6pt}
\includegraphics[width=1\textwidth,trim=0 214 7 229,clip]{PlotratioCddot.pdf}\par\vspace{2pt}
\includegraphics[width=1\textwidth,trim=0 38 7 279,clip]{PlotratioCddot.pdf}
\caption{Ratio $\ddot C_{\mathcal N=(4,4)}/\ddot C_{\mathcal N=4}$ of the second derivatives of the complexity as in Figure~\ref{fig:ratioCdot}. At late times the ratio approaches the same limit $1/\sqrt{y_\infty}$, eq.~\eqref{eq:ratioddot44late}, as $1/\hat t^{\,2}$.}
\label{fig:ratioCddot}
\end{figure}

At $t=0$ the two ratios coincide, since both rates vanish linearly in $t$. At late times they share the limit $1/\sqrt{y_\infty}$, but the $1/\hat t$ correction is absent in \eqref{eq:ratioddot44late}, because the $t$-independent term in \eqref{eq:pV44late} does not contribute to $\ddot C$. Figure~\ref{fig:ratioCddot} therefore looks like Figure~\ref{fig:ratioCdot}. The only difference is at early times. Indeed, for $n<1/4$ and large $y_0$ the ratio becomes negative while the particle, after crossing the core, climbs back towards $y_0$, that is between the passes $j$ odd and $j+1$ of Table~\ref{tab:passes}. Indeed, $\ddot C_K\propto\dd|p_{\rm eff}|/\dd t$ and, by \eqref{eq:pVposition}, $|p_{\rm eff}|^2=m^2\big[(1+\hat t^{\,2})\,y_0/y-1\big]$, so $|p_{\rm eff}|$ decreases only if $\dd\log y/\dd\hat t>2\hat t/(1+\hat t^{\,2})>0$, that is, only while $y$ grows. For the solution \eqref{eq:y44} this requires $n y_0-1>2\sqrt n\,\hat t$, hence a large $n\,y_0$, and, as $y_0\to\infty$, it can be met only for $n<1/4$.

The late-time limit $1/\sqrt{y_\infty}$ shared by \eqref{eq:ratio44late} and \eqref{eq:ratioddot44late} is, at large $y_0$, a function of the conical parameter alone, $1/\sqrt{y_\infty}\to\sqrt n\,\big|\sin\!\big(\tfrac{\pi}{2\sqrt n}\big)\big|$. It is natural to compare it with the static data of the same defect. For the $\mathcal N=(4,4)$ defect, $\mu_F=0$ and $g\mu_{F'}=4(n-1)/3$, the defect conformal weight $h_{\mathcal D}$ and the defect Weyl anomaly $b$ are \cite{Arav:2024exg,Conti:2025wwf}
\begin{equation}\label{eq:defectdata44}
h_{\mathcal D}=\frac{2\,(n-1)}{3\pi n}\, a^{\mathcal N=4}\,,\qquad b=12 \,(n-1) \,a^{\mathcal N=4}\,,
\end{equation}
where $a^{\mathcal N=4}=\frac{N^2}{4}$ is the $a$-anomaly coefficient of $\mathcal N=4$ SYM at large $N$. With $d_2=18\pi n\,h_{\mathcal D}$ \cite{Arav:2024exg}, the defect contribution to the entanglement entropy of a sphere of radius $\ell$ centred on the defect is $\Delta S=C_D\log(\ell/\delta)+\dots$, with $\delta$ a short-distance cutoff and $C_D=\frac13\big(b-\frac{d_2}{3}\big)=\frac13\big(b-6\pi n\,h_{\mathcal D}\big)$ \cite{Jensen:2018rxu,Conti:2025wwf}, which gives
\begin{equation}\label{eq:CD44}
C_D=\frac{8}{3}\,(n-1) \, a^{\mathcal N=4}\,.
\end{equation}
Like $1/\sqrt{y_\infty}-1=\frac{n-1}{2}+O\big((n-1)^2\big)$, the quantities \eqref{eq:defectdata44} and \eqref{eq:CD44} vanish linearly at $n=1$ and are positive for $n>1$. We return to this comparison in Section~\ref{sec:comments}.

\subsection{Summary of the motion, complexity and comments}
Since the study in the last two sections is quite technically intensive, the present section has the goal of briefly summarising the results of Sections \ref{sec:computing} and \ref{sec:section4}. The common setup is that of a probe that sits at the point $\mu^3=1$ on S$^5$, where $W=\frac{y}{g^2}$. It is released from rest at $(r,y)=(r_{uv},y_0)$. We consider $g=L^{-1}=1$,  and define
\begin{equation}
\epsilon= e^{-r_{uv}},\qquad \hat t= t/\epsilon,\qquad \sigma=\arctan\hat t\in[0,\tfrac\pi2),\qquad
e^{2r(t)}=\frac{1}{t^2+\epsilon^2}\quad\text{(universal infall)}\label{definicionssummary} .
\end{equation}
Here $\sigma$ is the AdS$_3$ proper time. The Poincar\'e horizon is at $\sigma=\pi/2$, reached as $t\to\infty$. The $y$-motion obeys $\mathcal K(\frac{\dd y}{\dd\sigma})^2+\frac{W(y)}{W(y_0)}=1$.  The covariant momentum  and the complexity rate are
\begin{equation}
p_{\rm eff}=-m\sqrt{\frac{y_0}{y(t)}\,(1+\hat t^{\,2})-1}\,,\qquad \dot C_K=-\frac{p_{\rm eff}}{\epsilon},\qquad \ddot C_K=-\frac{1}{\epsilon^2}\frac{\dd p_{\rm eff}}{\dd\hat t}\,.
\end{equation}
We now summarise the results of these quantities for the two case studies in this work.
\\
{\bf \underline{The case $\mathcal N=4$ SYM} \quad($q_I=0$, $n=1$, $P=y^2(y-1)$, $y_c=1$)}
\\
The trajectory for $y(t)$ is
\begin{equation}
y(t)=\frac{y_0(1+\hat t^{\,2})}{1+y_0\hat t^{\,2}}.\end{equation}
The coordinate $y$ decreases monotonically and reaches the axis $y=1$ only as $t\to\infty$, so $y_\infty=1$. The complexity is exactly quadratic at all times,
\begin{equation}
p_{\rm eff}=-m\sqrt{y_0}\,\hat t,\qquad \dot C_K=\frac{m\sqrt{y_0}}{\epsilon^2}\,t,\qquad \ddot C_K=\frac{m\sqrt{y_0}}{\epsilon^2}=\text{const},\qquad C_K=\frac{m\sqrt{y_0}}{2\epsilon^2}\,t^2 .
\end{equation}
Calling $z_0$ the regulator of the dual CFT state, one finds for ${\cal N}=4$ SYM $C_K=\frac{m t^2}{4z_0^2}$, the universal result of \cite{Caputa:2024sux}.
\\
{\bf \underline{The $\mathcal N=(4,4)$ defect} ~($q_1=q_2=0$, $q_3=1-\tfrac1n$, $P=y^2(y-\tfrac1n)$, $y_c=\tfrac1n$, $ny_0>1$)}
\\
The point $\mu^3=1$ is stable for $n>1$. For $n<1$ the stable locus is the arc $\mu^3=0$, where $t(y)$ is given in terms of elliptic integrals  with no explicit inverse. Using the definitions in eq. \eqref{definicionssummary},
the trajectory is
\begin{equation}
y(t)=\frac{y_0}{1+(ny_0-1)\sin^2\!\big(\frac{\sigma}{\sqrt n}\big)}.
\end{equation}
This is an oscillation in $\sigma$, with period $T=2\pi\sqrt n$. The core is reached at $\sigma_c=\tfrac\pi2\sqrt n$. Since  only $\sigma<\pi/2$ is available, the coordinate $y$ freezes at
\begin{equation}
y_\infty=\frac{y_0}{1+(ny_0-1)\,s^2}\ \ \ge\ \frac1n,\qquad s\equiv\sin\tfrac{\pi}{2\sqrt n},\quad c\equiv\cos\tfrac{\pi}{2\sqrt n}.\label{yinfinitysc}
\end{equation}
{\bf \underline{Rate of change in Complexity}.} 
\\
The rate of change of the holographic Krylov spread complexity is, 
\begin{equation}
\dot C_K=\frac{m}{\epsilon}\sqrt{\Big[1+(ny_0-1)\sin^2\!\tfrac{\sigma}{\sqrt n}\Big](1+\hat t^{\,2})-1}.
\end{equation}
Note that we have used both $\sigma$ and $\hat{t}$, taking into account the definitions of eq.(\ref{definicionssummary}). For early times, we find,
\begin{eqnarray}
& & \dot C_K=\frac{m}{\epsilon}\Big[A\,\hat t+B\,\hat t^{\,3}+O(\hat t^{\,5})\Big],\quad
C_K=m\Big[\tfrac{A}{2}\hat t^{\,2}+\tfrac B4\hat t^{\,4}+O(\hat t^{\,6})\Big],\\
& & 
A=\sqrt{\tfrac{ny_0+n-1}{n}},~~~~~~~~~B=\tfrac{(n-1)(ny_0-1)}{6n^{3/2}\sqrt{ny_0+n-1}} .\nonumber
\end{eqnarray}
For late times,  whether or not the core was crossed, we find
\begin{eqnarray}
& & \dot C_K=\frac{m}{\epsilon}\Big[\sqrt{\tfrac{y_0}{y_\infty}}\,\hat t-(ny_0-1)\,s\,c\sqrt{\tfrac{y_\infty}{ny_0}}+\frac{D}{\hat t}+O(\hat t^{-2})\Big],\\
& & 
D=\frac{(ny_0-1)\big[(n-1)y_0s^2+y_\infty c^2\big]\sqrt{y_\infty}}{2n\,y_0^{3/2}} .\nonumber
\end{eqnarray}
{We have used the definitions in eq.(\ref{yinfinitysc}) for $s,c$. Let us compare the  defect with $\mathcal N=4$ (for the same $m$, $y_0$, $r_{uv}$).}
For the first derivative, the exact ratio is
\begin{equation}
\frac{\dot C_{(4,4)}}{\dot C_{\mathcal N=4}}=\frac{\sqrt{[1+(ny_0-1)\sin^2(\frac{\sigma}{\sqrt n})](1+\hat t^{\,2})-1}}{\sqrt{y_0}\,\hat t}.\end{equation}

For the second derivative, the ratio at large times is, 
\begin{equation}
\frac{\ddot C_{(4,4)}}{\ddot C_{\mathcal N=4}}=\frac{1}{\sqrt{y_\infty}}-\frac{(ny_0-1)\big[~(n-1)y_0s^2+y_\infty c^2~\big]\sqrt{y_\infty}}{2ny_0^2}\,\frac{1}{\hat t^{\,2}}+O(\hat t^{-3}).
\label{messil}\end{equation}
\subsubsection{Some Comments}\label{sec:comments}
\begin{itemize}
    \item{For the ${\cal N}=(4,4)$ defect at the point $\mu^3=1$ we have, after setting $g=1$, $W(y)=y$ and $P(y)=y^2\big(y-\tfrac1n\big)$. For our choice of (active) coordinates $(t,r,y)$ the induced metric is
    \begin{equation}
  ds_{ind}^2= y\Big[-e^{2r}dt^2+dr^2 + \frac{n ~dy^2}{4y^2(n y-1)} \Big].
    \end{equation}
    After the change of coordinates $n~y=\cosh^2{\chi}$, the transverse term becomes $d\chi^2$ and the relevant part of the metric reads
    \begin{equation}
    ds_{ind}^2= d\chi^2+\frac{\cosh^2\chi}{n}\big(-e^{2r}dt^2+dr^2\big) .
    \end{equation}
    On the solution for $r(t)$, $-e^{2r}dt^2+dr^2=-d\sigma^2$, with $\sigma(t)$ defined in eq.~(\ref{definicionssummary}), so that for the $\chi$-motion
 \begin{equation}
    ds_{ind}^2= d\chi^2-{\cosh^2\chi}\left(\frac{d\sigma}{\sqrt{n}}\right)^2 .
    \end{equation}
    In other words, this is a particle moving in global AdS$_2$ of unit radius, with rescaled time $\tau=\sigma/\sqrt n$. Its timelike geodesics, $\tanh\chi=\tanh\chi_0\cos\tau$, are eq.~(\ref{kun}), with period $2\pi$ in $\tau$, that is $2\pi\sqrt n$ in $\sigma$. This is the reason behind the simple analytic solution we found.}
\item{Consider eq.~(\ref{eq:ratio44}) for the ratio of the rates-of-change of the complexity, in the presence of the defect and in ${\cal N}=4$ SYM. For large times $(\hat{t}\to\infty,\ \sigma\to\frac{\pi}{2})$, we have at leading order
\begin{equation}
 R_{\infty}=\frac{\dot{C}_{(4,4)}}{\dot{C}_{ {\cal N}=4}}=\frac{1}{\sqrt{y_\infty}}=\sqrt{\frac{\cos^2\left(\frac{\pi}{2\sqrt{n}}\right) + n y_0 \sin^2\left(\frac{\pi}{2\sqrt{n}} \right)}{y_0}}.
\end{equation}
Expanding this quantity around $n=1$ we find
\begin{equation}
R_{\infty}= 1+ \frac{n-1}{2}-\left[\frac18+\frac{\pi^2}{32}\Big(1-\frac{1}{y_0}\Big)\right](n-1)^2+{\cal O}\big((n-1)^3\big).
\end{equation}
Notice that, to first order in $n-1$, this quantity is {\it independent of the initial position $y_0$}, and $R_\infty-1$ vanishes linearly at $n=1$, as the defect data in eqs.~(\ref{eq:defectdata44}), (\ref{eq:CD44}). The dependence on $y_0$ only enters at order $(n-1)^2$, and disappears for any $n$ at large $y_0$, where $R_\infty\to\sqrt n\,\big|\sin\!\big(\tfrac{\pi}{2\sqrt n}\big)\big|$. In other words, this is a quantity of interest to be computed in QFT and compared with the holographic result. The same happens to the quotient in eq.~(\ref{eq:ratioddot44late}) at late times, see also eq.~(\ref{messil}). In fact
\begin{equation}
\widehat{R}_{\infty}=\frac{\ddot{C}_{{\cal N}=(4,4)}}{\ddot{C}_{{\cal N}=4}}\Big|_{\hat{t}\to\infty}= \frac{1}{\sqrt{y_{\infty}} }=R_\infty .
\end{equation}
In contrast, the value of the same quotient at $t=0$, eq.~(\ref{eq:ratioddot44early}), depends on the initial position $y_0$ already at first order,
\begin{equation}
\widehat{R}_{0}= \sqrt{1+\frac{n-1}{n y_0}}=1+\frac{n-1}{2y_0}+ {\cal O}\big((n-1)^2\big).
\end{equation}
This is not comparable to anomalies like those in eqs.~(\ref{eq:defectdata44}), (\ref{eq:CD44}), as it depends on the initial conditions. Let us stress that $R_{\infty}$ and $\widehat{R}_{\infty}$ should not be thought of as anomalies. In fact, for a very large defect parameter, $n\to\infty$, both $R_{\infty}$ and $\widehat{R}_\infty$ tend to $\sqrt{\frac{\pi^2}{4}+\frac{1}{y_0}}$. This is very different from the linear growth in $n$ of $b$ and $C_D$ in eqs.~(\ref{eq:defectdata44}) and (\ref{eq:CD44}), while $h_{\mathcal D}$ tends to a constant.
}
\item{Another interesting quantity to study is the quotient of the complexity acceleration at early and late times. The acceleration was proposed to be related to the central charge of the field theory (or the number of degrees of freedom, away from a conformal point) \cite{Nunez:2026kwr}. For flows across dimensions it was proposed that $\ddot{C}(t)$ is co-monotonic with the central charge $c_{flow}$. We can indeed consider the quotient
\begin{equation}
Q=\frac{\ddot{C}_{{\cal N}=(4,4)}(t=0)}{\ddot{C}_{{\cal N}=(4,4)}(t\to\infty)}=\frac{\widehat R_0}{\widehat R_\infty}= \sqrt{\frac{(ny_0 +n-1)\,y_{\infty}}{n y_0}} = 1-\frac{y_0-1}{2y_0}(n-1)+{\cal O}\big((n-1)^2\big).
\end{equation}
The acceleration of the complexity for ${\cal N}=4$ is a constant, so $Q_{{\cal N}=4}=1$. For $n>1$ (stable geodesics) and $y_0>1$, we find $Q<1$, decreasing with $n$: the acceleration grows from its early-time value, which for large $y_0$ is close to the ${\cal N}=4$ one ($\widehat R_0\to1$), to the defect-dependent late-time value $\widehat R_\infty$. If $\ddot C$ is co-monotonic with the number of degrees of freedom, this indicates that the effective central charge in the late-time regime, which resolves the defect, is bigger than in the early-time regime, where the theory is well approximated by ${\cal N}=4$ SYM. Note that the interpretation of the central charge as a number of degrees of freedom should be taken with care, as this is a flow across dimensions.
}
\item{Equation (\ref{eq:ysigma}) can be interpreted as the conserved energy of a particle with position-dependent mass $M(y)=2\mathcal K(y)$ that moves in a potential $V=\frac{W(y)}{W(y_0)}$, with total energy normalised to one. From this viewpoint, the oscillation that we found in eq.~(\ref{kun}) is expected. After the change $n~y=\cosh^2\chi$, eq.~(\ref{eq:ysigma}) reads
\begin{equation}
\frac{n}{\cosh^2\chi}\Big(\frac{d\chi}{d\sigma}\Big)^2+\frac{\cosh^2\chi}{\cosh^2\chi_0}=1\,.
\end{equation}
The mass is regular at the core $\chi=0$, where the potential has its minimum, and the particle oscillates between $\chi=\chi_0$ and $\chi=-\chi_0$, the latter on the opposite side of the $(y,z)$ plane.}
\end{itemize}

\section{Conclusions}\label{conclusions}

In this work we studied how a superconformal monodromy defect of $\mathcal N=4$ SYM modifies the growth of the Krylov spread complexity of the locally excited state (in the presence of the defect) $|\psi\rangle=e^{-\epsilon H}\mathcal O(x_0)|0\rangle_{\mathcal D}$. We used  the fully backreacted type IIB duals of \cite{Arav:2024exg,Conti:2025wwf}. We modelled the state by a probe of mass $m=\Delta$ released from rest at $(r_{uv},y_0)$. 

First, we classified the geodesics that can sit at fixed angles on the squashed $\text{S}^5$. For generic charges these are the three points where a single $\mu^I=1$. Larger sets appear in the truncations of Appendix~\ref{app:truncations}. Only the point with the largest charge $q_I$ is stable; for the $\mathcal N=(4,4)$ defect this is $\mu^3=1$ when $n>1$, and the arc $\mu^3=0$ when $n<1$ (see Appendix~\ref{app:stability}). On these loci the dynamics separates. The motion in the AdS$_3$ factor, eq.~\eqref{eq:req}, is that of a radial geodesic in Poincar\'e AdS$_3$, independent of the charges, of $n$ and of the point on $\text{S}^5$. All the defect information is in the motion along the cigar (the $y$-coordinate), which is the one-dimensional energy-conservation problem \eqref{eq:ysigma} in the AdS$_3$ proper time $\sigma$. After this, we solved the problem in closed form. When the two charges entering $W$ coincide, the solution is a Jacobi elliptic function, eq.~\eqref{eq:ysolreal}, which becomes elementary for $\mathcal N=4$ SYM and the $\mathcal N=(4,4)$ defect, see eq.~\eqref{eq:y44}. Otherwise, it is hyperelliptic. The defect conical parameter $n$ controls the qualitative behaviour. The probe reaches the smooth core in finite time if and only if $n<1$. The number of crossings and returns is listed in Table~\ref{tab:passes}. In all cases $y$ freezes at $y_\infty$ as the probe crosses the Poincar\'e horizon, see Section~\ref{sec:freezing}. 

We  then proposed the covariant prescription in eq.~\eqref{eq:proposal}, in which the rate of spread complexity is the norm of the spatial momentum measured by the static observer. Our proposal  reproduces the results of \cite{Caputa:2024sux,Fatemiabhari:2025poq,Fatemiabhari:2026goj,Fatemiabhari:2026rob} and splits exactly into AdS$_3$ and cigar components, as seen in eq.~\eqref{eq:momentum-components-41}. We obtained explicit expressions for $\dot C_K$ and $\ddot C_K$. In $\mathcal N=4$ SYM the complexity growth is exactly quadratic. For the $\mathcal N=(4,4)$ defect, at late times the growth  of the spread complexity is quadratic. The ratio of derivatives $\dot{C}$ in the $(4,4)$ case to $\dot{C}$ in $\mathcal N=4$ SYM tends to $1/\sqrt{y_\infty}$. This lies between $1$ and $\sqrt n$ for $n>1$ and below $\sqrt n$ for $n<1$, where it shows dips and hills near $n=1/j^2$. The ratio of second derivatives reaches the same limit.

Let us briefly summarise the physical interpretation of these results.
The  picture  is simple. The AdS$_3$ fibration geometrises the conformal group SL$(2,\mathbb R)\times$ SL$(2,\mathbb R)$ preserved by the defect. Since the Hamiltonian generates translations along the defect $\Sigma$, the universal infall $r(t)$ is the bulk image of the kinematics fixed by the global part of the conformal group. This is why the CFT$_2$ on the defect ``rules'' the AdS$_3$ motion. The defect leaves its imprint in the transverse motion, represented by the coordinate $y(t)$ in this paper. In fact, the warp factor $W(y)$ acts as a gravitational potential, through the lapse $N=\sqrt{W}\,e^{r}$, and pulls the probe towards the core at $y_c$. The rate of change in complexity $\dot{C}$ measures the rapidity of the probe relative to the static observers, as shown by eq.~\eqref{eq:identity}, in the spirit of \cite{Li:2025fqz}. The late-time enhancement $\sqrt{\frac{W(y_0)}{W(y_\infty)}}$ indicates how deep into the potential the probe has fallen when it reaches the AdS-horizon.  For the $\mathcal N=(4,4)$ defect, the conical parameter $n$ acts as a clock rate for the transverse dynamics, with period $2\pi\sqrt n$. This suggests that the Lanczos coefficients carry defect-channel data as in \cite{Billo:2016cpy}. For an excess angle, $n>1$, the probe never reaches the core and complexity grows faster than in $\mathcal N=4$ SYM. This is the same behaviour observed in the quantities $b$ and $h_{\mathcal D}$ in eq.\eqref{eq:defectdata44}. For a deficit angle, $n<1$, the probe crosses the smooth tip and the growth is slower. However, we stress that these trajectories are finely tuned, since $\mu^3=1$ is unstable for $n<1$.
\\
The results above open a number of problems, which we list here.
\begin{itemize}\setlength{\itemsep}{1pt}\setlength{\parskip}{0pt}
\item \emph{A field-theory benchmark.} The return amplitude is the two-point function of $\mathcal O$ in the presence of the defect, governed by the bulk-to-defect OPE \cite{Billo:2016cpy}. The Lanczos coefficients can be computed for free monodromy defects using the results of \cite{Soderberg:2017oaa,Giombi:2021uae,Bianchi:2021snj}. At strong coupling and large $\Delta$, the Euclidean geodesic in the same geometry gives the return amplitude in closed form for the $\mathcal N=(4,4)$ defect. Comparing this with \eqref{eq:proposal} would test the momentum-complexity relation beyond SL$(2,\mathbb R)$  states.
The geometric interpretation of Lanczos coefficients in \cite{arXiv:2608.16982} suggests another avenue for relating Krylov-space geometry to the bulk defect geometry.%
\item \emph{Protected sectors.} The supersymmetric R\'enyi entropies, $b$ and $d_{1,2}$ are protected \cite{Bianchi:2019sxz,Bianchi:2019umv,Bachas:2025brp,Wang:2020xkc}. One-point functions of chiral primaries are  captured by supergravity for Gukov--Witten defects \cite{Choi:2024ktc},{ and have been studied for monodromy defects in \cite{CalvoCastro:2026mlx}; see also \cite{Rodriguez-Gomez:2026mjj} for holographic correlators of giant gravitons}. Two-point functions in charged sectors are argued to be exact in \cite{Bianchi:2026ukq}. A resolved spread complexity, obtained by projecting $\mathcal O$ onto fixed spin around $\Sigma$ and dual to the fixed-charge Routhian set-up of \cite{Chatzis:2026oou, Chatzis:2026ekd}, could then be computed at all couplings.
\item \emph{Defect RG flows and $c$-functions.} The  acceleration of the complexity is a candidate monotonic quantity for defect RG flows \cite{Nunez:2026kwr,Nunez:2026vhw}. This second derivative should be compared with the $b$-theorem and its relatives \cite{Jensen:2015swa,Kobayashi:2018lil,Wang:2021mdq,Cuomo:2021rkm,Cuomo:2023qvp,CarrenoBolla:2023sos,CarrenoBolla:2023vrv} and with $b$-extremisation \cite{Wang:2020xkc}. RG flows across dimensions  like the ones we have here and compact $y$ (spindles and discs) are the natural continuation. Comparisons with entanglement $c$-functions for defects and interfaces \cite{arXiv:2510.00123} and timelike entanglement $c$-functions \cite{Nunez:2025gxq,Nunez:2025ppd, Nunez:2025puk, Giataganas:2025div} may clarify whether normalised complexity derivatives can be monotonic.
\item \emph{Other defects and backgrounds.} The same analysis applies to monodromy defects in ABJM \cite{Arav:2024wyg}, to defects in 5d $Sp(N)$ and 6d $(1,0)$ theories \cite{Conti:2025wyj} and in 6d $(2,0)$ theories \cite{Capuozzo:2023fll,Gutperle:2022pgw,Gutperle:2023yrd,Bah:2021hei}; to Gukov--Witten surface defects and their bubbling geometries \cite{Bomans:2024vii,Gomis:2007fi,Drukker:2008wr,Cuomo:2026kuo}, to vortex loops in ABJM \cite{Drukker:2008jm,Cuomo:2026kuo} and to charge-conjugation monodromy defects of $\mathcal N=4$ SYM \cite{Gomis:2025gzb}. This connects with LLM backgrounds and Coulomb-branch flows \cite{Chatzis:2025dnu, Chatzis:2026vzl, Anabalon:2024che, Anabalon:2026yxk}, which share the STU structure; and to non-conformal Dp-brane defects \cite{Conti:2025qwn}. Supersymmetric large-$N$ quantum mechanics and matrix models \cite{arXiv:2608.29816,Roychowdhury:2026igc,Alfinito:2026yex} offer complementary settings for testing complexity in symmetry-twisted sectors.
\item \emph{Other probes of the defect.} Natural companions to our calculated quantity are the volume and action complexity of the defect \cite{Chapman:2018bqj}, including a ``defect complexity charge'' from the volume deficit near $\Sigma$, and timelike entanglement along the defect \cite{Doi:2022iyj} and the view of the flavour monodromy as the boundary of a topological symmetry operator  which links the defect to the SymTFT \cite{Brennan:2024fgj,Apruzzi:2021nmk,Apruzzi:2022rei}.
\end{itemize}

\section*{Acknowledgements}
 
We thank Chris Couzens, Ali Fatemiabhari, Horatiu Nastase, Alfonso Ramallo and Dibakar Roychowdhury for useful discussions. AC is partially supported by the grants from the Spanish government MCIU-22-PID2021-123021NB-I00 and MCIU-25-PID2024-161500NB-I00. AC is funded by the Severo Ochoa fellowship PA-23-BP22-019. AC also acknowledges financial support from the University of Oviedo (Excellence Mobility Grant 2026, II Plan Plurianual de Investigación y Recursos Humanos 2025–2028) for a research stay at the University of Oxford, and thanks the host group there for their kind hospitality during the preparation of part of this work. CN is supported by STFC’s grants UKRI4243, ST/Y509644- 1, ST/X000648/1 and ST/T000813/1 .
 
\appendix

\section{More details on the monodromy defect solution}\label{app:5Dsolution}

In this appendix we collect further details on the ${\cal{N}}=(0,2)$ superconformal monodromy defect in ${\cal{N}}=4$ SYM.
 
The solution \eqref{eq:5Dmetric} is a solution of the $D=5$ STU, U$(1)^3$ gauged supergravity, whose Lagrangian is \cite{Ferrero:2021etw}
\begin{equation}\label{eq:STULagrangian}
\mathcal L=1*\left[R-\mathcal V-\frac12\sum_{I=1}^3\big(X^I\big)^{-2}\big(\partial X^I\big)^2-\frac14\sum_{I=1}^3\big(X^I\big)^{-2}\big(F^I\big)^2\right]-F^1\wedge F^2\wedge A^3 ,
\end{equation}
where $A^I$, $I=1,2,3$, are three U(1) gauge fields with field strengths $F^I=\dd A^I$. The three scalars $X^I>0$ satisfy $X^1X^2X^3=1$, and can be written in terms of two canonically normalised scalars $\varphi_1$, $\varphi_2$ as
\begin{equation}
X^1=e^{-\frac{\varphi_1}{\sqrt6}-\frac{\varphi_2}{\sqrt2}},\qquad X^2=e^{-\frac{\varphi_1}{\sqrt6}+\frac{\varphi_2}{\sqrt2}},\qquad X^3=e^{\frac{2\varphi_1}{\sqrt6}} .
\end{equation}
The potential is
\begin{equation}\label{eq:STUpotential}
\mathcal V=-4g^2\sum_{I=1}^3\big(X^I\big)^{-1} ,
\end{equation}
so that the vacuum with $X^I=1$ and $A^I=0$ is $\mathrm{AdS}_5$ of radius $L=1/g$. \\

Although we do not consider it here, the solution \eqref{eq:5Dmetric} admits a one-parameter deformation that breaks supersymmetry \cite{Conti:2025wwf}. With a constant $\nu$, it is obtained by replacing
\begin{equation}
P\;\to\;H-y^2-\nu y,\qquad
A^I\;\to\;\left(\alpha^I-\sqrt{1-\frac{\nu}{q_I}}\;\frac{n}{g}\,\frac{y}{h_I}\right)\dd z ,
\end{equation}
and $\nu=0$ gives back the supersymmetric solution \eqref{eq:5Dmetric}.

\subsection{Uplift to type IIB}\label{app:upliftIIB}

The solution can be uplifted to type IIB supergravity on $\text{S}^5$ \cite{Cvetic:1999xp}. The ten-dimensional metric is
\begin{equation}\label{eq:upliftmetric}
\dd s_{10}^2=\tilde\Delta^{1/2}\,\dd s_5^2+\frac{1}{g^2\,\tilde\Delta^{1/2}}\sum_{I=1}^3 \big(X^I\big)^{-1}
\Big[(\dd\mu^I)^2+(\mu^I)^2\big(\dd\phi_I+g\,A^I\big)^2\Big].
\end{equation}
The $\mu^I$ obey $\sum_I(\mu^I)^2=1$. They are parametrised by two angles on $\text{S}^2$:
\begin{equation}\label{eq:mus}
\mu^1=\sin\theta,\qquad \mu^2=\cos\theta\,\sin\psi,\qquad \mu^3=\cos\theta\,\cos\psi .
\end{equation}
The $\phi_I$ are three $2\pi$-periodic angles. The function $\tilde\Delta$ depends only on the scalars and on the sphere coordinates
\begin{equation}\label{eq:Deltatilde}
\tilde\Delta=\sum_{I=1}^3 X^I(\mu^I)^2 .
\end{equation}
The self-dual five-form is $F_{5}=G_{5}+\ast G_{5}$, with
\begin{equation}\label{eq:F5}
\begin{aligned}
G_{5}={}&2g\sum_I\Big(\big(X^I\big)^2(\mu^I)^2-\tilde\Delta\,X^I\Big) \text{vol}_{5} -\frac{1}{2g}\sum_I \big(X^I\big)^{-1}\,\star_5\,\dd X^I\wedge\dd\big((\mu^I)^2\big)\\
&+ \frac{1}{2g^2}\sum_I \big(X^I\big)^{-2}\,\dd\big((\mu^I)^2\big) \wedge \big( \dd\phi_I+gA^I\big)\wedge\star_5 F^I .
\end{aligned}
\end{equation}
Here $F^I=\dd A^I$, $\text{vol}_{5}$ is the volume form of $\dd s_5^2$, and $\star_5$ is the Hodge dual with respect to $\dd s_5^2$. All other type IIB fields are zero.

\subsection{Parameters in terms of the defect data}\label{app:parameters}

We now review, following \cite{Arav:2024exg,Conti:2025wwf}, how the parameters of the solution \eqref{eq:5Dmetric}, namely the charges $q_I$ and the position $y_c$ of the core, are expressed in terms of the data of the dual defect: the conical parameter $n$ and the monodromies.

The monodromies $\hat\mu_I$ are defined in \eqref{eq:monodromies}; since $y/h_I\to1$ at the boundary, \eqref{eq:5Dmetric} gives $\hat\mu_I=\alpha^I-n/g$. Supersymmetry imposes the constraint \eqref{eq:muR} on the R-symmetry monodromy, and the two independent flavour monodromies $\mu_F$, $\mu_{F'}$ are defined in \eqref{eq:muF}.

The four parameters $(q_1,q_2,q_3,y_c)$ are fixed in terms of $(n,\mu_F,\mu_{F'})$ by three conditions at the core:
\begin{itemize}
\item the core is the largest root of $P$, so that $P(y_c)=0$;
\item the core is smooth. Near $y_c$, $P\simeq P'(y_c)(y-y_c)$, and with $y-y_c=P'(y_c)\rho^2$ the $(y,z)$ part of the metric \eqref{eq:5Dmetric} becomes proportional to $\dd\rho^2+n^2P'(y_c)^2\rho^2\dd z^2/y_c^2$, where we used $H(y_c)=y_c^2$, since $P(y_c)=0$. Since $z$ has period $2\pi$, regularity requires
\begin{equation}
n^2=\frac{y_c^2}{P'(y_c)^2}\,;
\end{equation}
\item the gauge fields are regular at the core, where the $z$ circle shrinks, so that $A^I(y_c)=0$. This fixes $\alpha^I=n\,y_c/\big(g\,h_I(y_c)\big)$, and therefore
\begin{equation}
g\hat\mu_I=-\frac{n\,q_I}{y_c+q_I}\,.
\end{equation}
\end{itemize}
With the second condition the bulk geometry is smooth at the core, and the conical singularity parametrised by $n$ only appears in the boundary metric. The last condition gives three equations, one of which is the supersymmetry constraint on $\mu_R$. Solving these conditions, the core value is
\begin{equation}
y_{c} = \frac{( 2 ( 1 +2 n)-3 g \mu_{F'}) (3 g (\mu_{F'} - 2 \mu_{F} ) +4 (1+ 2n)) (3 g (2 \mu_{F} + \mu_{F'} )+ 4 (1+ 2n))}{864 n^3},
\end{equation}
and the charges are
\begin{equation}
\begin{aligned}
q_1 & = \frac{(2 (1 + 2n) -3 g \mu_{F'} ) (3 g (\mu_{F'} - 2 \mu_{F})+4 (1 + 2n)) (-3 g (2 \mu_{F} + \mu_{F'})+4 (n-1))}{864 n^3}, \\[2mm]
q_2 & = \frac{( 2 (1 + 2n) -3 g \mu_{F'} ) (3 g ( 2\mu_{F}- \mu_{F'}) +4 (n-1) ) (3 g (2 \mu_{F} + \mu_{F'})+ 4( 1+ 2n))}{864 n^3}, \\[2mm]
q_3 & = \frac{(3 g \mu_{F'} + 2 (n-1) ) (3 g (\mu_{F'} - 2 \mu_F)+ 4 (1 + 2n)) (3 g (2 \mu_{F} + \mu_{F'})+4 (1 + 2n))}{864 n^3}.
\end{aligned}
\end{equation}

\section{More details on the geodesics}\label{app:moregeodesics}

In this appendix we collect some details on the solution of the geodesic equations of Section~\ref{sec:computing}. In Appendix~\ref{app:truncations} we discuss special values of the $q_I$ for which the solution lies in a truncation of the STU model, in Appendix~\ref{app:reom} we show how the $r$ and $y$ equations reduce to \eqref{eq:req}, and in Appendix~\ref{app:elliptic} we solve the elliptic integral \eqref{eq:yintlinear}, both when the roots $y_\pm$ are real and when they are complex.

\subsection{Special values of the charges}\label{app:truncations}

We first note that if $q_I=0$, then $h_I=y$ and $A^I=(\alpha^I-n/g)\,\dd z=\hat\mu_I\,\dd z$ is constant in $y$. Since the gauge fields must vanish at the core, where the $z$ circle shrinks \cite{Conti:2025wwf} (see Appendix~\ref{app:parameters}), such a gauge field vanishes identically, together with its monodromy, $\hat\mu_I=0$.
 
\medskip
\noindent\textbf{Truncation to minimal gauged supergravity: $q_1=q_2=q_3\equiv q$.} With $h\equiv y+q$,
\begin{equation}
H=h^3,\qquad P=h^3-y^2,\qquad X^I=1,\qquad A^1=A^2=A^3 ,
\end{equation}
whose solutions uplift to type IIB on any $\mathrm{SE}_5$. Supersymmetry fixes $g\hat\mu_I=(1-n)/3$, so the monodromy lies in the R-symmetry and is non-trivial only for $n\neq1$. Since $\tilde\Delta=1$, the warp factor $W=(y+q)/g^2$ is angle-independent and every point of $\text{S}^5$ is allowed. In this case supersymmetry is not enhanced, and the solution preserves $\mathcal N=(0,2)$, as for generic charges.
 
\medskip
\noindent\textbf{Enhancement to $\mathcal N=(2,2)$: $q_3=0$.} Now $h_3=y$ and, by the remark above, $A^3=\hat\mu_3=0$, so that
\begin{equation}
H=y\,h_1h_2,\qquad P=y\big(h_1h_2-y\big).
\end{equation}
In this case the solution exhibits enhancement to $\mathcal N=(2,2)$ supersymmetry \cite{Arav:2024exg}. For $q_1\neq q_2$, both non-zero, the $X^I$ stay linearly independent, so, as in the generic case, the allowed points have one $\mu^I=1$:
\begin{equation}
W\big|_{\mu^1=1}=\frac{\sqrt{y\,h_2}}{g^2},\qquad
W\big|_{\mu^2=1}=\frac{\sqrt{y\,h_1}}{g^2},\qquad
W\big|_{\mu^3=1}=\frac{\sqrt{h_1h_2}}{g^2}.
\end{equation}
 
\medskip
\noindent\textbf{Truncation to Romans theory: $q_1=q_2\equiv q\neq q_3$.} With $h_1=h_2=h\equiv y+q$,
\begin{equation}
H=h^2h_3,\qquad P=h^2h_3-y^2,\qquad X^1=X^2=\Big(\frac{h_3}{h}\Big)^{1/3},\qquad
X^3=\Big(\frac{h}{h_3}\Big)^{2/3},
\end{equation}
and $A^1=A^2$, $\hat\mu_1=\hat\mu_2$. The solution lies in the abelian sector of Romans' $\mathrm{SU}(2)\times\mathrm{U}(1)$ gauged supergravity \cite{Romans:1985ps,Lu:1999bw,Arav:2024exg}, with $A^1=A^2$ in the Cartan of $\mathrm{SU}(2)$. The warp factor depends only on $(\mu^3)^2=\cos^2\theta\cos^2\psi$,
\begin{equation}\label{eq:WRomans}
W=\frac{1}{g^2}\sqrt{h\,\big(h_3-(q_3-q)\,(\mu^3)^2\big)}\,,
\end{equation}
and \eqref{eq:dDelta} gives $\partial_\theta\tilde\Delta=\sin2\theta\cos^2\psi\,(X^1-X^3)$, $\partial_\psi\tilde\Delta=\cos^2\theta\sin2\psi\,(X^1-X^3)$. The consistent set is thus larger than in the generic case: the arc $\mu^3=0$ ($\psi=\pi/2$), with $W=\sqrt{h\,h_3}/g^2$, and the point $\mu^3=1$, with $W=(y+q)/g^2$. Setting $q_3=q$ recovers minimal gauged supergravity.
 
\medskip
\noindent\textbf{Enhancement to $\mathcal N=(4,4)$: $q_1=q_2=0$.} This is the $q=0$ limit of the Romans case,
\begin{equation}
H=y^2(y+q_3),\qquad P=y^2(y+q_3-1).
\end{equation}
By the remark above, $A^1=A^2=0$ and $\hat\mu_1=\hat\mu_2=0$, so that $g\hat\mu_3=1-n$. Supersymmetry is enhanced to small $\mathcal N=(4,4)$ and the defect is necessarily conical \cite{Arav:2024exg}. From \eqref{eq:WRomans} at $q=0$, the consistent set is as in the Romans case: the arc $\mu^3=0$ with $W=\sqrt{y(y+q_3)}/g^2$, and the point $\mu^3=1$ with $W=y/g^2$.

\subsection{More details on the equations of motion for $r$ and $y$}\label{app:reom}

In this appendix we derive the equation of motion \eqref{eq:req} for $r(t)$. Starting from the Lagrangian \eqref{eq:W0}, conservation of $\mathcal H$ gives a single first-order relation, \eqref{eq:Fdef}, between the two unknown functions $r(t)$ and $y(t)$, which is not enough to determine both. We therefore combine it with the $y$ equation $\mathcal E_y=0$, where
\begin{equation}
\mathcal E_y\equiv\frac{\dd}{\dd t}\frac{\partial L}{\partial\dot y}-\frac{\partial L}{\partial y} .
\end{equation}
Differentiating \eqref{eq:Fdef} in time gives
\begin{equation}
2\dot y\,\ddot y=\dot F=\frac{\partial F}{\partial r}\,\dot r+\frac{\partial F}{\partial\dot r}\,\ddot r+\frac{\partial F}{\partial y}\,\dot y ,
\end{equation}
with
\begin{equation}
\frac{\partial F}{\partial r}=\frac{2e^{2r}\mathcal H^2-4e^{4r}m^2W}{\mathcal H^2\mathcal K},\qquad
\frac{\partial F}{\partial\dot r}=-\frac{2\dot r}{\mathcal K},\qquad
\frac{\partial F}{\partial y}=-\frac{m^2e^{4r}W'}{\mathcal H^2\mathcal K}-\frac{\mathcal K'}{\mathcal K}\,F .
\end{equation}
Dividing by $2\dot y$, and using $F=\dot y^2$ in the term coming from $\mathcal K'$,
\begin{equation}\label{eq:yddot}
\ddot y=\frac{\dot r\big(e^{2r}\mathcal H^2-2e^{4r}m^2W\big)-\mathcal H^2\dot r\,\ddot r}{\mathcal H^2\mathcal K\,\dot y}
-\frac{m^2e^{4r}W'}{2\mathcal H^2\mathcal K}-\frac{\mathcal K'}{2\mathcal K}\,\dot y^2 .
\end{equation}
By \eqref{eq:onshell}, the momentum becomes $p_y=\mathcal H\,\mathcal K\,\dot y\,e^{-2r}$ and the force term becomes
\begin{equation}
\frac{\partial L}{\partial y}=-\frac{m\Big(W'\big[e^{2r}-\dot r^2-\mathcal K\dot y^2\big]-W\mathcal K'\dot y^2\Big)}{2\sqrt{W\big[e^{2r}-\dot r^2-\mathcal K\dot y^2\big]}}
=-\frac{m^2e^{2r}W'}{2\mathcal H}+\frac{\mathcal H\,e^{-2r}\mathcal K'}{2}\,\dot y^2 ,
\end{equation}
so that
\begin{equation}\label{eq:Ey}
\mathcal E_y=\mathcal H\,e^{-2r}\Big[\mathcal K\ddot y-2\mathcal K\dot r\dot y+\tfrac12\mathcal K'\dot y^2+\frac{m^2e^{4r}W'}{2\mathcal H^2}\Big].
\end{equation}
Inserting \eqref{eq:yddot}, the terms with $W'$ and $\mathcal K'$ cancel. Replacing $\mathcal H^2\mathcal K\dot y^2$ with \eqref{eq:Fdef}, the dependence on $m$, $W$ and $\mathcal K$ cancels as well, leaving
\begin{equation}\label{eq:Eyfinal}
\mathcal E_y=-\frac{\mathcal H\,e^{-2r}\,\dot r}{\dot y}\,\big(\ddot r-2\dot r^2+e^{2r}\big).
\end{equation}
The bracket is proportional to the $r$ equation. With \eqref{eq:onshell} one has $p_r=\mathcal H\,\dot r\,e^{-2r}$ and $\partial L/\partial r=-\mathcal H$, so
\begin{equation}\label{eq:Er}
\mathcal E_r\equiv\frac{\dd}{\dd t}\frac{\partial L}{\partial\dot r}-\frac{\partial L}{\partial r}=\mathcal H\,e^{-2r}\big(\ddot r-2\dot r^2+e^{2r}\big),
\end{equation}
and $\mathcal E_y=-(\dot r/\dot y)\,\mathcal E_r$. This is the identity $\dd \mathcal H/\dd t=\dot r\,\mathcal E_r+\dot y\,\mathcal E_y$ at fixed $\mathcal H$; for the full Lagrangian \eqref{eq:Lthetapsi} it would also contain $\dot\theta\,\mathcal E_\theta+\dot\psi\,\mathcal E_\psi$, which vanishes on the truncation. Hence, for $\dot r\neq0$ and $\dot y\neq0$, the $r$ and $y$ equations both reduce to
\begin{equation}
\ddot r-2\dot r^2+e^{2r}=0\,,
\end{equation}
which is the first relation in \eqref{eq:req}.

\subsection{Elliptic integrals}\label{app:elliptic}

In this appendix, we evaluate the integral \eqref{eq:yintlinear}, providing additional details. \\

{\sloppy
We first comment on why the case of generic charges cannot be treated in the same way. At the point $\mu^I=1$ the integrand of \eqref{eq:yint0} contains the nested square root $\sqrt{W(y_0)-W(y)}$. The inner root can be removed with the Euler substitution $\sqrt{(y+q_J)(y+q_K)}=(y+q_J)\,s$, but the polynomial under the remaining square root then has degree eight in $s$, so the integral stays hyperelliptic. This is why we restrict to $h_J=h_K$, where $W$ is linear in $y$ and the polynomial is a quartic.\par} 

Any integral of the form $\int\dd y/\sqrt{\mathcal P(y)}$, with $\mathcal P$ a polynomial of degree three or four, can be brought, by a change of integration variable $y'\to\vartheta$, to the standard form
\begin{equation}
F(\varphi,k)=\int_0^\varphi\frac{\dd\vartheta}{\sqrt{1-k^2\sin^2\vartheta}}\,,
\end{equation}
that is the incomplete elliptic integral of the first kind with modulus $k$. Its inverse defines the Jacobi elliptic functions: if $u=F(\varphi,k)$, then $\operatorname{sn}(u,k)=\sin\varphi$ and $\operatorname{cn}(u,k)=\cos\varphi$. For $k=0$ they reduce to $\sin u$ and $\cos u$. We also denote by $K(k)\equiv F(\pi/2,k)$ the complete elliptic integral of the first kind. The change of variables, and the value of $k$, depend on the nature of the roots. Since $P>0$ for $y>y_c$, the roots $y_\pm$ are either real and smaller than $y_c$, or complex conjugate. ~\\

If $y_\pm$ are real, with $y_0>y_c>y_+>y_-$, we change integration variable in \eqref{eq:yintlinear} from $y'$ to $\vartheta$, with
\begin{equation}
\sin^2\vartheta=\frac{(y_c-y_-)(y_0-y')}{(y_0-y_c)(y'-y_-)}\,,\qquad
k^2=\frac{(y_0-y_c)(y_+-y_-)}{(y_0-y_+)(y_c-y_-)}\,.
\end{equation}
The angle $\vartheta$ runs from $0$ at $y'=y_0$ to $\varphi$ at $y'=y$, where
\begin{equation}
\sin^2\varphi=\frac{(y_c-y_-)(y_0-y)}{(y_0-y_c)(y-y_-)}\,,
\end{equation}
and reaches $\varphi_c=\pi/2$ at the core. The integral \eqref{eq:yintlinear} then becomes $F(\varphi,k)=u(t)$, with $u(t)$ given in \eqref{eq:ureal}. Inverting, $\sin\varphi=\operatorname{sn}u$, and solving the change of variables for $y$ gives \eqref{eq:ysolreal}. The core value \eqref{eq:uc} is $u_c=F(\pi/2,k)=K(k)$, so the condition \eqref{eq:corecondition} reads $\frac{\pi}{2}\sqrt{(y_0-y_+)(y_c-y_-)/(y_0+q)}>K(k)$.~\\

Here we solve \eqref{eq:yintlinear} when the roots $y_\pm$ in \eqref{eq:Proots} are complex conjugate, $y_\pm=\beta\pm i\alpha$. We define $d_0^2=(y_0-\beta)^2+\alpha^2$ and $d_c^2=(y_c-\beta)^2+\alpha^2$, the squared distances of $y_0$ and $y_c$ from the complex roots. We now change integration variable from $y'$ to $\vartheta$, with
\begin{equation}
\cos\vartheta=\frac{(y'-y_c)d_0-(y_0-y')d_c}{(y'-y_c)d_0+(y_0-y')d_c}\,,\qquad
k^2=\frac{(y_0-y_c)^2-(d_0-d_c)^2}{4d_0d_c}\,.
\end{equation}
The angle $\vartheta$ runs from $0$ at $y'=y_0$ to $\varphi$ at $y'=y$, where
\begin{equation}
\cos\varphi=\frac{(y-y_c)d_0-(y_0-y)d_c}{(y-y_c)d_0+(y_0-y)d_c}\,,
\end{equation}
and reaches $\varphi_c=\pi$ at the core. The integral \eqref{eq:yintlinear} then becomes $F(\varphi,k)=u(t)$, with
\begin{equation}
u(t)\equiv2\sqrt{\frac{d_0d_c}{y_0+q}}\;\arctan\!\big(e^{r_{uv}}t\big).
\end{equation}
Inverting, $\cos\varphi=\operatorname{cn}u$, and
\begin{equation}\label{eq:ysolcomplex}
y(t)=\frac{y_0\,d_c\,\big(1+\operatorname{cn}u(t)\big)+y_c\,d_0\,\big(1-\operatorname{cn}u(t)\big)}{d_c\,\big(1+\operatorname{cn}u(t)\big)+d_0\,\big(1-\operatorname{cn}u(t)\big)}\,.
\end{equation}
As required, $u(0)=0$ and $y(0)=y_0$. The core $\varphi_c=\pi$ now corresponds to
\begin{equation}\label{eq:uccomplex}
u_c\equiv F(\pi,k)=2K(k)\,,
\end{equation}
since $\sin^2\vartheta$ is symmetric about $\pi/2$. The discussion below \eqref{eq:uc} goes through unchanged with this value of $u_c$, so the particle reaches the core in finite time if and only if
\begin{equation}\label{eq:coreconditioncomplex}
\pi\sqrt{\frac{d_0d_c}{y_0+q}}>2K(k)\,,
\end{equation}
and otherwise approaches $y_\infty>y_c$, given by \eqref{eq:ysolcomplex} at $u=u(\infty)$.

\section{Stability of the geodesics}\label{app:stability}

Here we determine which of the loci $\mu^I=1$ are stable for given $q_I$.
In Section~\ref{sec:computing} we found that, for generic charges, the trajectory can sit at fixed angles only at the three points where a single $\mu^I=1$. A point is linearly stable if it is a local minimum of $\tilde\Delta$, and unstable if it is a saddle or a maximum: a massive particle is pulled towards the smallest values of $\tilde\Delta$, where the warp factor is smallest.

The coordinates $(\theta,\psi)$ of \eqref{eq:mus} are singular at $\mu^1=1$ ($\theta=\pi/2$), where $\psi$ is not defined. We therefore use, around the point $\mu^I=1$, the local coordinates
\begin{equation}
\mu^J=u,\qquad \mu^K=v,\qquad \mu^I=\sqrt{1-u^2-v^2},\qquad \{I,J,K\}=\{1,2,3\},
\end{equation}
in which the point sits at $u=v=0$. In these coordinates
\begin{equation}\label{eq:Deltauv}
\tilde\Delta=X^I\big(1-u^2-v^2\big)+X^J u^2+X^K v^2
=X^I+\big(X^J-X^I\big)u^2+\big(X^K-X^I\big)v^2 .
\end{equation}
Since $\tilde\Delta$ is exactly quadratic in $(u,v)$, its gradient vanishes at $u=v=0$ and its Hessian is constant,
\begin{equation}\label{eq:HessDelta}
\partial_a\partial_b\tilde\Delta=2\begin{pmatrix} X^J-X^I & 0\\ 0 & X^K-X^I\end{pmatrix},\qquad
\det\big(\partial_a\partial_b\tilde\Delta\big)=4\big(X^I-X^J\big)\big(X^I-X^K\big),
\end{equation}
with $a,b\in\{u,v\}$. The point $\mu^I=1$ is a local minimum of $\tilde\Delta$ if and only if $\partial_u^2\tilde\Delta>0$ and $\det(\partial_a\partial_b\tilde\Delta)>0$, that is
\begin{equation}\label{eq:mincondition}
X^I<X^J\qquad\text{and}\qquad X^I<X^K .
\end{equation}
Similarly, it is a local maximum if $X^I$ is the largest of the three, and a saddle if $X^I$ lies between the other two. Out of the three consistent points, one is therefore stable and two are unstable. 

The condition \eqref{eq:mincondition} is evaluated at each $y$, but it selects the same point along the whole trajectory. From \eqref{eq:5Dmetric},
\begin{equation}
X^I-X^J=H^{1/3}\,\frac{h_J-h_I}{h_I\,h_J}=H^{1/3}\,\frac{q_J-q_I}{h_I\,h_J},
\end{equation}
so for $h_I>0$ the ordering of the $X^I$ is the ordering of the $q_I$ reversed, and does not depend on $y$. The stable geodesic sits at the point $\mu^I=1$ with the largest charge $q_I$. Consistently, at that point the warp factor $W=\sqrt{h_Jh_K}/g^2$ is the smallest of the three.

When two of the $X^I$ coincide the Hessian \eqref{eq:HessDelta} acquires a zero eigenvalue, and the critical points are no longer isolated. Along the corresponding direction there is no restoring force. A small displacement along it neither oscillates back nor grows: the particle simply sits at a neighbouring critical point, which is itself a consistent radial geodesic. 
We call such geodesics marginally stable. In the cases below $\tilde\Delta$ is exactly constant along the flat directions, not only to quadratic order, so higher-order terms cannot turn this into an instability. For the $\mathcal N=(4,4)$ defect, $q=0$ and $q_3=1-1/n$ from \eqref{eq:q3n}, so the point $\mu^3=1$ is stable for $n>1$, while for $n<1$ the stable locus is the arc $\mu^3=0$. In minimal gauged supergravity $\tilde\Delta=1$, the Hessian vanishes identically, and every point of $\text{S}^5$ is marginally stable.

\bibliographystyle{JHEP}

\bibliography{ref}

\end{document}